%% file: main-lett.tex
\documentclass[prl,aps,twocolumn,showpacs,superscriptaddress,floatfix]{revtex4-2}

\usepackage{graphicx}
\usepackage[export]{adjustbox}
\usepackage{dcolumn}
\usepackage{upgreek}
\usepackage{bm,dsfont}
\usepackage{amssymb,mathtools}
\usepackage{booktabs}
\usepackage{color}
\usepackage{microtype}
\usepackage[T1]{fontenc}
\usepackage{lmodern}
\usepackage[shortlabels]{enumitem}
\usepackage{changes}
\usepackage{physics}
\usepackage{derivative}
\usepackage{pgfplots}
\usepackage{tikz}
\usepackage{tikz-cd}
\usepackage{placeins}
\usepackage[colorlinks,plainpages=false,pdfpagemode=UseNone,pdfstartview=FitBH]{hyperref}
\usepackage{sidecap}
\usepackage{orcidlink}

\allowdisplaybreaks
\hypersetup{
colorlinks = true,
linkcolor = [rgb]{0.0,0.14,0.4},
citecolor = [rgb]{0,0.5,0},
urlcolor = [rgb]{0.6,0,0}}
\definecolor{eggplant}{RGB}{180,33,147}

\definecolor{citecolor}{rgb}{0.20,0.78,0.78}

\begin{document}

\title{Navigating the Kohn-Sham Energy Landscape with Neural Fock Flow}

\author{Yuxuan Zeng\orcidlink{0009-0004-8954-4377}}
\affiliation{School of Artificial Intelligence and Data Science, University of Science and Technology of China, Hefei 230026, China}

\author{Xiaodong Cao\orcidlink{0000-0002-5397-025X}}
\affiliation{School of Artificial Intelligence and Data Science, University of Science and Technology of China, Hefei 230026, China}
\affiliation{Suzhou Institute for Advanced Research, University of Science and Technology of China, Suzhou 215123, China}

\author{Taoyuze Lv\orcidlink{0000-0002-8281-5048}}
\email{taoyuze.lv@ustc.edu.cn}
\affiliation{School of Artificial Intelligence and Data Science, University of Science and Technology of China, Hefei 230026, China}
\affiliation{Suzhou Institute for Advanced Research, University of Science and Technology of China, Suzhou 215123, China}

\author{Zhicheng Zhong\orcidlink{0000-0003-1507-4814}}
\email{zczhong@ustc.edu.cn}
\affiliation{School of Artificial Intelligence and Data Science, University of Science and Technology of China, Hefei 230026, China}
\affiliation{Suzhou Institute for Advanced Research, University of Science and Technology of China, Suzhou 215123, China}

\date{\today}
\pacs{}
\begin{abstract}
Determining the ground-state electronic structure of solids is a constrained variational problem, yet prevailing deep-learning density functional theory models remain confined to static structural inference. Here, we introduce NeurFock, shifting toward learning self-consistent (SC) electronic dynamics via a continuous Riemannian gradient flow on the Grassmann manifold. Driven by a learned real-space exchange-correlation potential, this flow steers states to SC solutions while resolving distinct local minima; with this potential alone, converged flows reliably reconstruct electronic properties across complex unseen configurations and chemically diverse crystals. Interestingly, NeurFock naturally captures SC responses to external perturbations, extending applicability beyond static models. In this Letter, we demonstrate that SC electronic dynamics is learnable, moving beyond structure-to-property mappings to help bridge artificial intelligence and realistic electronic-structure theory.
\end{abstract}
\maketitle

\emph{Introduction.---}
Modern Kohn-Sham (KS) density functional theory (DFT)~\cite{ks-theo} formulates the ground-state (GS) electronic structure of a solid as the minimum of the KS energy $E_{\rm KS}$ over a constrained space of electronic states. The charge density $\rho\left(\mathbf{r}\right)$ defines the effective potential $v_{\rm KS}\left[\rho\right]\left(\mathbf{r}\right)$, which in turn governs the electronic states, necessitating the iterative self-consistent-field (SCF) procedure~\cite{PhysRevB.20.4981}. To bypass SCF, recent deep-learning approaches cast electronic-structure prediction as an end-to-end static mapping from atomic geometry directly to converged GS quantities, exemplified by DeepH~\cite{li2022deep} for Hamiltonians, DeepDM~\cite{deepdm} for density matrices (DMs), and their extensions to universal materials datasets~\cite{rhohd-43k,deeph-u,hamgnn}. While inspiring, reducing a constrained variational problem to a direct structure-to-property mapping discards the self-consistent (SC) feedback between electronic states and effective potentials~\cite{orbital-free}. Consequently, such static models lose access to non-self-consistent (NSC) regions of the KS energy landscape, miss competing local minima, and cannot naturally capture electronic responses to external perturbations. This motivates our central question: Can we move beyond static structure-to-property mappings and instead learn the functional potential needed to navigate the KS energy landscape toward self-consistency?

In this Letter, we address this challenge by using an equivariant graph neural network (GNN) to drive SC electronic evolution across the KS energy landscape. Starting from a crystal configuration and an inexpensive initial DM, our model preserves physical DM constraints through a rigorous mathematical formulation and learns the NSC mapping from electronic states to the exchange-correlation (XC) potential, guiding them to the SC solution of $E_{\rm KS}$. In spirit, this formulation closely parallels the time-dependent variational principle in imaginary time~\cite{tdvp}. Across both complex systems and a general-purpose crystal dataset, our approach reconstructs charge densities, band structures, and GS Hamiltonians with accuracy comparable to leading static models. Moreover, it accurately reproduces dielectric screening in bilayer MoS$_\text{2}$ under an external electric field, demonstrating that learning to navigate the KS energy landscape extends to a broader range of realistic physical scenarios than static mappings.

\begin{figure*}[t]
    \centering
    \includegraphics[width=\linewidth]{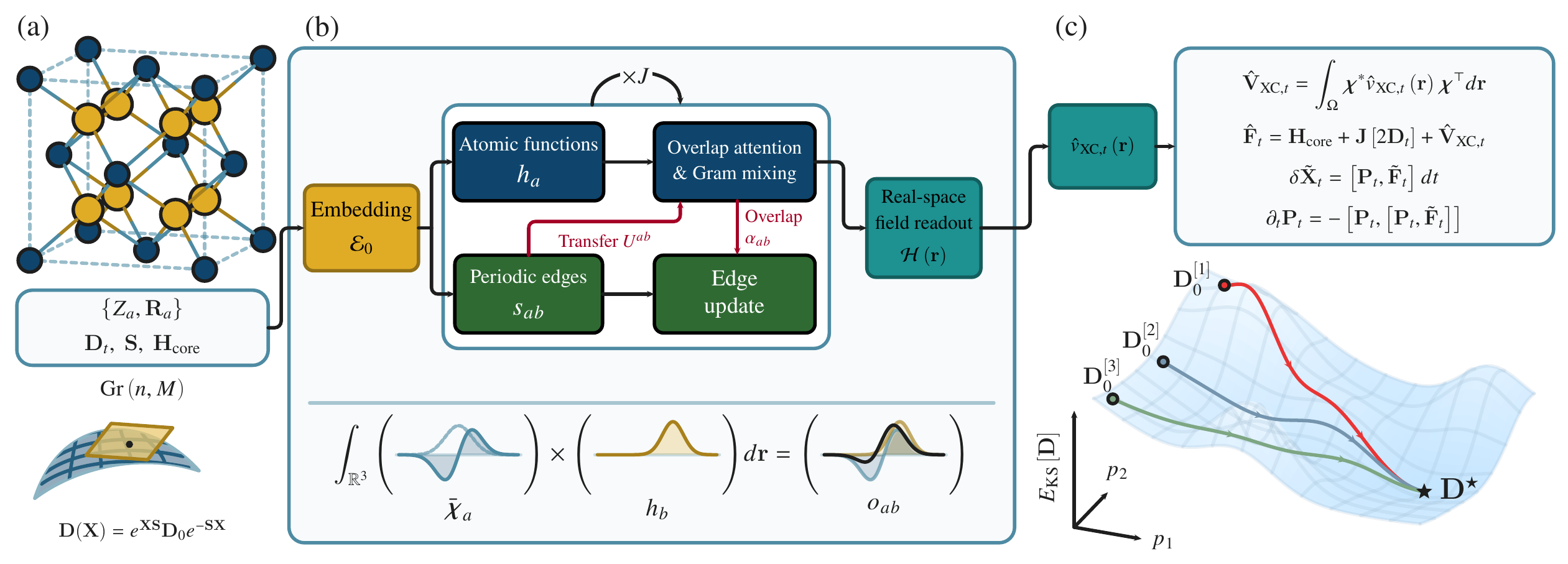}
    \caption{Workflow of NeurFock. (a) The crystal structure $\mathcal{M}=\left\{Z_a,\mathbf{R}_a\right\}$, specified by atomic species $Z_a$ and coordinates $\mathbf{R}_a$, serves as the input to NeurFock together with the DM at the $t$-th flow step $\mathbf{D}_t \in {\rm Gr}\left(n,M\right)$, overlap matrix $\mathbf{S}$, and core Hamiltonian $\mathbf{H}_{\rm core}$. (b) NeurFock constructs atomic functions $h_a$ over a locally orthonormalized AO basis $\bar{\chi}_a$ and computes message-passing attention $\alpha_{ab}$ through overlap integrals (Eqs.~\eqref{eq:ao-rep} and~\eqref{eq:overlap-attn}). (c) The learned $\hat{v}_{{\rm XC},t}\left(\mathbf{r}\right)$ is projected onto the AO basis to obtain $\hat{\mathbf{V}}_{{\rm XC},t}$, which is combined with the exact $\mathbf{H}_{\rm core}$ and $\mathbf{J}\left[2\mathbf{D}_t\right]$ to construct the Fock matrix and subsequently orthonormalized to obtain $\tilde{\mathbf{F}}_t$. The Riemannian gradient flow (Eqs.~\eqref{eq:flow-gen} and~\eqref{eq:grassmann-flow}) gives the generator $\delta \tilde{\mathbf{X}}_t$ to update $\mathbf{P}_t$ to $\mathbf{P}_{t+dt}$, which is transformed back to $\mathbf{D}_{t+dt}$ for the next flow step.}
    \label{fig:illustration}
\end{figure*}

\emph{Parameterizing DM on the Grassmann manifold.---}
We consider a closed-shell periodic crystal with $N_{\rm e}=2n$ electrons per unit cell $\Omega$ within zero-temperature KS-DFT, expanding the electronic states in a finite Bloch-adapted atomic-orbital (AO) basis $\{\chi_\mu:\Omega\to\mathbb{C}\}_{\mu=1}^{M}$. For brevity, we omit the Bloch wave vector $\mathbf{k}$ hereafter, with total densities and energies understood as sums over $\mathbf{k}$-points. In this basis, we denote the occupied orbital coefficients by $\mathbf{C}\in\mathbb{C}^{M\times n}$ and define the AO overlap matrix 
\begin{align}
    \mathbf{S} := \left[\int_{\Omega}\chi_\mu^*(\mathbf{r})\chi_\nu(\mathbf{r})d\mathbf{r}\right]^M_{\mu,\nu=1}\in\mathbb{C}^{M\times M}.
    \label{eq:overlap-mat}
\end{align}
With $\mathbf{C}^\dagger\mathbf{S}\mathbf{C}=\mathbf{I}_n$, the DM is $\mathbf{D}=\mathbf{C}\mathbf{C}^\dagger$ and the charge density reads $\rho_{\mathbf{D}}(\mathbf{r})=2\sum_{\mu,\nu=1}^{M}D_{\mu\nu}\chi_\mu(\mathbf{r})\chi_\nu^*(\mathbf{r})$. Valid DMs must satisfy Hermiticity, generalized idempotency, and electron-number conservation~\cite{deepdm}, meaning that neural networks (NNs) directly regressing DM matrix elements, regardless of how low their prediction errors are, can at best produce numerical approximations that fail to satisfy the fundamental constraints~\cite{rhohd-43k}. We tackle this challenge by parameterizing DMs on the Grassmann manifold~\cite{grassmann-dm} $\mathrm{Gr}(n,M)\cong\{\mathbf{D}\in\mathbb{C}^{M\times M}:\mathbf{D}^\dagger=\mathbf{D},\;\mathbf{D}\mathbf{S}\mathbf{D}=\mathbf{D},\;{\rm Tr}(\mathbf{D}\mathbf{S})=n\}$, which not only guarantees that DMs satisfy the above constraints but also identifies infinitely many equivalent sets of orbitals spanning the same occupied subspace as a single point on the manifold.

In this framework, any initial occupied-orbital matrix $\mathbf{C}_0\in\mathbb{C}^{M\times n}$ satisfying $\mathbf{C}_0^\dagger\mathbf{S}\mathbf{C}_0=\mathbf{I}_n$ defines a DM $\mathbf{D}_0=\mathbf{C}_0\mathbf{C}_0^\dagger$, which already lies on $\mathrm{Gr}\left(n,M\right)$. Starting from $\mathbf{D}_0$, we parameterize DMs via an anti-Hermitian generator $\mathbf{X}=-\mathbf{X}^\dagger\in\mathbb{C}^{M\times M}$ through the exponential transformation~\cite{deepdm}
\begin{align}
    \mathbf{C}(\mathbf{X})=e^{\mathbf{X}\mathbf{S}}\mathbf{C}_0,\quad \mathbf{D}(\mathbf{X})=e^{\mathbf{X}\mathbf{S}}\mathbf{D}_0e^{-\mathbf{S}\mathbf{X}}.
    \label{eq:exp-transf}
\end{align}
By construction, every $\mathbf{D}(\mathbf{X})$ remains strictly on $\mathrm{Gr}(n,M)$, converting the constrained optimization over $\mathbf{D}$ into an unconstrained update of $\mathbf{X}$. Before proceeding, we simplify this representation via L\"owdin orthonormalization~\cite{lowdin}, defining $\mathbf{P}:=\mathbf{S}^{1/2}\mathbf{D}\mathbf{S}^{1/2}$ and $\tilde{\mathbf{X}}:=\mathbf{S}^{1/2}\mathbf{X}\mathbf{S}^{1/2}$. This reduces generalized idempotency and the exponential parameterization to
\begin{align}
    \mathbf{P}^2=\mathbf{P},\quad \mathbf{P}\left(\tilde{\mathbf{X}}\right)=e^{\tilde{\mathbf{X}}}\mathbf{P}_0 e^{-\tilde{\mathbf{X}}},
    \label{eq:lowdin}
\end{align}
where $\tilde{\mathbf{X}}$ remains anti-Hermitian and $e^{\tilde{\mathbf{X}}}$ becomes strictly unitary, eliminating explicit $\mathbf{S}$-dependence from subsequent manifold updates and improving numerical efficiency and stability.

\emph{Riemannian gradient flow.---}
The GS electronic state is obtained from the constrained energy minimization $\mathbf{D}^\star=\arg\min_{\mathbf{D}\in\mathrm{Gr}\left(n,M\right)}E_{\rm KS}\left[\mathbf{D}\right]$, where the total KS energy $E_{\rm KS}\left[\mathbf{D}\right]$ combines the core, ionic, Hartree, and XC contributions. Differentiating $E_{\rm KS}[\mathbf{D}]$ with respect to $\mathbf{D}$ defines the Fock matrix $\mathbf{F}$, orthonormalized as $\tilde{\mathbf{F}}_t := \mathbf{S}^{-1/2}\mathbf{F}[\mathbf{D}_t]\mathbf{S}^{-1/2}$. Advancing $\mathbf{P}_t$ over an infinitesimal step $dt$ via $\mathbf{P}_{t+dt} = e^{\delta\tilde{\mathbf{X}}_t}\mathbf{P}_t e^{-\delta\tilde{\mathbf{X}}_t}$ expands to $d\mathbf{P}_t = \left[\delta\tilde{\mathbf{X}}_t, \mathbf{P}_t\right]$ at first order. Substituting $d\mathbf{P}_t$ into $dE_{\rm KS} = 2{\rm Tr}\left(\tilde{\mathbf{F}}_t d\mathbf{P}_t\right)$ and using the cyclic invariance of the trace gives $dE_{\rm KS} = 2{\rm Tr}\left(\delta\tilde{\mathbf{X}}_t\left[\mathbf{P}_t,\tilde{\mathbf{F}}_t\right]\right)$. Choosing the steepest-descent generator
\begin{align}
    \delta\tilde{\mathbf{X}}_t = \left[\mathbf{P}_t, \tilde{\mathbf{F}}_t\right]dt
    \label{eq:flow-gen}
\end{align}
leads to the imaginary-time double-commutator flow~\cite{ht2m-1j91} on $\mathrm{Gr}(n,M)$
\begin{align}
    \partial_t \mathbf{P}_t = -\left[\mathbf{P}_t, \left[\mathbf{P}_t, \tilde{\mathbf{F}}_t\right]\right].
    \label{eq:grassmann-flow}
\end{align}
Since $\left[\mathbf{P}_t,\tilde{\mathbf{F}}_t\right]$ is anti-Hermitian, the KS energy decreases monotonically along the flow, $dE_{\rm KS}/dt = -2\left\|\left[\mathbf{P}_t,\tilde{\mathbf{F}}_t\right]\right\| _F^2 \le 0$, smoothly driving $\mathbf{D}_t$ toward a SC stationary point where $\left[\mathbf{P}^\star,\tilde{\mathbf{F}}\left[\mathbf{D}^\star\right]\right] = \mathbf{0}$. In brief, Eq.~\eqref{eq:flow-gen} is used to update the DM, while Eq.~\eqref{eq:grassmann-flow} serves as the convergence criterion.

\emph{Exploring KS energy landscape with NeurFock.---}
Formally, the Fock matrix takes the form
\begin{align}
    \mathbf{F}[\mathbf{D}]=\mathbf{H}_{\rm core}+\mathbf{J}[2\mathbf{D}]+\mathbf{V}_{\rm XC}[\mathbf{D}],
    \label{eq:fock-mat}
\end{align}
where $\mathbf{H}_{\rm core}$ is determined by the atomic species and geometry of the system and describes the electronic kinetic energy and external potential, while $\mathbf{J}[2\mathbf{D}]$ accounts for classical mean-field Coulomb repulsion. Both can be calculated analytically, whereas the complex many-body interactions that cannot be treated analytically are encoded in $\mathbf{V}_{\rm XC}[\mathbf{D}]$. Learning $\mathbf{V}_{\rm XC}\left[\mathbf{D}\right]$ directly with a NN thus seems the obvious choice; however, we deliberately shift the supervision target to the real-space scalar XC potential $v_{\rm XC}\left(\mathbf{r}\right)$. Doing so eliminates basis-set dependence~\cite{deeph-r}, obviates explicit Hermiticity-enforcing symmetrization ($\mathbf{V}_{\rm XC}=\mathbf{V}_{\rm XC}^\dagger$), and more directly exploits electronic nearsightedness~\cite{nearsight}. Besides, the scalar potential can be readily substituted into Eq.~\eqref{eq:fock-mat} through $\hat{\mathbf{V}}_{\mathrm{XC}} = \left[ \langle \chi_\mu \vert \hat{v}_{\mathrm{XC}} \vert \chi_\nu \rangle \right]_{\mu,\nu=1}^M$.

To learn this quantity, we introduce NeurFock, a higher-order equivariant GNN that takes the crystal configuration $\mathcal{M}$ and the current electronic state $\left\{\mathbf{D}_t,\mathbf{S},\mathbf{H}_{\rm core}\right\}$ as inputs to predict $v_{\rm XC}\left[\mathbf{D}_t\right]\left(\mathbf{r}\right)$. For each training configuration, we sample a diverse set of electronic states $\left\{\mathbf{D}_p\right\}$ on $\mathrm{Gr}\left(n,M\right)$ and evaluate their reference $v_{\rm XC}^{\left(p\right)}\left(\mathbf{r}\right)$ as supervision targets. It should be noted that the XC potential is typically dominated by a large static background determined by the atomic structure and GS electronic configuration, whereas density-induced variations around the GS are generally much smaller~\cite{RevModPhys.73.515,10.1063/5.0341316}. Since supervising $v_{\rm XC}\left(\mathbf{r}\right)$ alone may weaken sensitivity to state-dependent perturbations, we train NeurFock with the composite loss
\begin{align}
    \mathcal{L}&=\mathbb{E}_{\mathcal{M},p,\mathbf{r}}\left[\left(\hat{v}_{\rm XC}^{\left(p\right)}-v_{\rm XC}^{\left(p\right)}\right)^2\right]\nonumber\\
    &\quad+\frac{1}{2}\mathbb{E}_{\mathcal{M},p\neq q,\mathbf{r}}\left[\left(\hat{v}_{\rm XC}^{\left(p\right)}-\hat{v}_{\rm XC}^{\left(q\right)}-v_{\rm XC}^{\left(p\right)}+v_{\rm XC}^{\left(q\right)}\right)^2\right],
\end{align}
where $\mathbb{E}$ denotes the batch average, $p$ and $q$ index distinct electronic states, and $\hat{v}_{\rm XC}^{\left(p\right)}:=\hat{v}_{\rm XC}\left[\mathbf{D}_p\right]\left(\mathbf{r}\right)$ and $v_{\rm XC}^{\left(p\right)}:=v_{\rm XC}^{\left(p\right)}\left(\mathbf{r}\right)$ are evaluated at real-space probe points $\mathbf{r}$.

NeurFock represents each atom $a$'s features by expansion coefficients $h_{am\mu}$ over the locally orthonormalized AO basis
\begin{align}
    \bar{\chi}_{a\mu}\left(\mathbf{r}\right)=\sum_{\nu}\left(\mathbf{S}_a^{-1/2}\right)_{\mu\nu}\chi_{a\nu}\left(\mathbf{r}\right),
\end{align}
matching the representation of $\left\{\mathbf{D},\mathbf{S},\mathbf{H}_{\rm core}\right\}$. The atomic functions and overlap-integral message-passing attention across periodic edges are then defined as~\cite{boa}
\begin{align}
    h_{am}\left(\mathbf{r}\right)&:=\sum_\mu h_{am\mu}\bar{\chi}_{a\mu}\left(\mathbf{r}\right),
    \label{eq:ao-rep}\\
    \alpha_{abmm'}&:=\int_{\mathbb{R}^3}q_{am}\left(\mathbf{r}\right)\left(U^{ab}k_{bm'}\right)\left(\mathbf{r}\right)d\mathbf{r}.
    \label{eq:overlap-attn}
\end{align}
Here $a$ and $b$ index neighboring atoms, $m$ and $m'$ label feature channels, $q_{am}\left(\mathbf{r}\right)$ and $k_{bm'}\left(\mathbf{r}\right)$ are learnable equivariant linear projections of the atomic functions $h_a\left(\mathbf{r}\right)$ and $h_b\left(\mathbf{r}\right)$, and $U^{ab}$ transfers $k_{bm'}$ into atom $a$'s local basis while incorporating local blocks of $\left\{\mathbf{D},\mathbf{S},\mathbf{H}_{\rm core}\right\}$. Owing to the local orthonormality of $\bar{\chi}_{a\mu}$ and the $O\left(3\right)$-equivariance of $U^{ab}$, Eq.~\eqref{eq:overlap-attn} reduces directly to an $O\left(3\right)$-invariant inner product of AO coefficients for weighting message aggregation (see the Supplemental Material (SM)~\cite{supp} for the proof of equivariance). The resulting atomic functions are refined through on-site overlap and combined with inexpensive semi-local density descriptors in a real-space field readout $\mathcal{H}\left(\mathbf{r}\right)$ to predict $\hat{v}_{\rm XC}\left[\mathbf{D}\right]\left(\mathbf{r}\right)$ (see SM~\cite{supp}). During dynamical inference at flow time $t$, the predicted potential $\hat{v}_{\rm XC}\left[\mathbf{D}_t\right]\left(\mathbf{r}\right)$ is substituted into Eq.~\eqref{eq:fock-mat} to construct the neural Fock matrix $\hat{\mathbf{F}}_t$, whose orthonormalized form $\tilde{\mathbf{F}}_t=\mathbf{S}^{-1/2}\hat{\mathbf{F}}_t\mathbf{S}^{-1/2}$ closes the generator-driven Grassmann flow in Eqs.~\eqref{eq:flow-gen} and \eqref{eq:grassmann-flow}.

\begin{figure}[t]
    \centering
    \includegraphics[width=\linewidth]{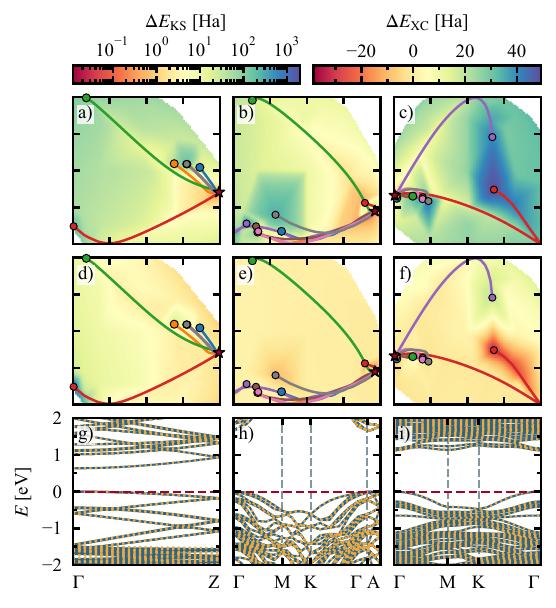}
    \caption{Riemannian gradient flow on energy landscapes and band-structure reconstruction for OOD systems. Columns correspond to CNT, SiC, and MoS$_2$; rows show the $\Delta E_{\rm KS}\left[\mathbf{D}_t\right]$ (a)-(c) and $\Delta E_{\rm XC}\left[\mathbf{D}_t\right]$ (d)-(f) landscapes (energy differences relative to $\mathbf{D}^\star$) and band structures (g)-(i). Landscapes are projected onto the top two principal components~\cite{pca-ref}, $p_1$ and $p_2$, of each system's DMs, where blank regions violate the ${\rm Gr}\left(n,M\right)$ constraint. Colored trajectories trace gradient flows from distinct initial guesses (see SM~\cite{supp}), and the star marks $\mathbf{D}^\star$. In the band plots, blue solid lines denote DFT references, and yellow dashed lines show bands reconstructed from the DM converged from the SAD guess~\cite{hegely2022multilevel}.}
    \label{fig:ood-e-band}
\end{figure}

\begin{table}[b]
\centering
\caption{OOD performance. $\Delta E_{\rm KS}$ denotes the maximum KS energy difference across converged states, and the percentage of steps with increasing $E_{\rm KS}$ quantifies the empirical Lyapunov-like dissipation of the flow. For electronic properties, $\varepsilon_{\rho}:=\frac{1}{N_{\rm e}}\int_{\Omega} \left\vert\rho_{\mathbf{D}}\left(\mathbf{r}\right)-\hat{\rho}_{\mathbf{D}}\left(\mathbf{r}\right)\right\vert d\mathbf{r}$ measures the reconstructed charge-density error, while the band MAE is evaluated over $\left[-2,2\right]$~eV.}
\label{tab:ood}
\setlength{\tabcolsep}{3pt}
\begin{tabular}{lcccc}
\toprule
System & $\Delta E_{\rm KS}$ [mHa] & $E_{\rm KS}$ rises [\%] & $\varepsilon_{\rho}$ [\%] & Band Err. [meV] \\
\midrule
CNT & 0.0016 & 0 & 0.0212 & 0.21 \\
SiC & 0.0006 & 0 & 0.0306 & 0.66 \\
MoS$_\text{2}$ & 0.0012 & 0 & 0.0647 & 1.66 \\
\botrule
\end{tabular}
\end{table}

\begin{figure*}[t]
    \centering
    \includegraphics[width=\linewidth]{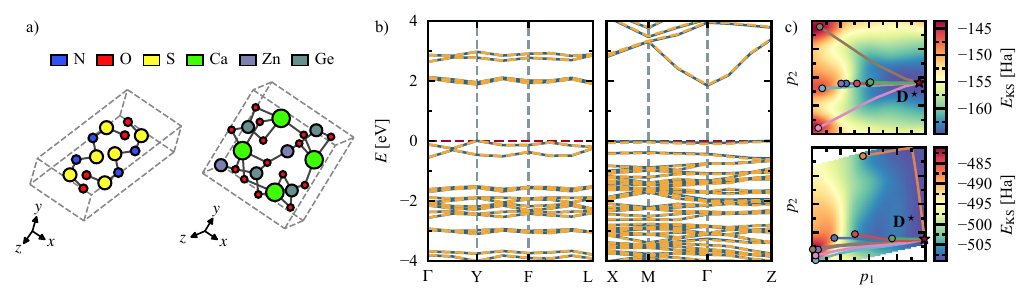}
    \caption{Performance of the universal NeurFock model on two unseen validation compounds. (a) Crystal structures of S$_3$(NO)$_2$ [mp-3496] and Ca$_2$ZnGe$_2$O$_7$ [mp-18596]. (b) Corresponding band structures obtained from SC solutions converged from the SAD initial guess; line styles follow Fig.~\ref{fig:ood-e-band}. (c) Multi-initialization trajectories of NeurFock on the $E_{\rm KS}$ landscapes of S$_3$(NO)$_2$ (top) and Ca$_2$ZnGe$_2$O$_7$ (bottom).}
    \label{fig:universal}
\end{figure*}

\emph{Generalization to OOD complex systems.---}
We first evaluate the out-of-distribution (OOD) generalization of NeurFock on specific material systems, a classic task in electronic-structure deep learning~\cite{li2022deep}. In our case, we generate 120 training configurations through random thermal perturbations of three systems: a 1D zigzag carbon-nanotube (CNT)~\cite{cnt} containing 64 C atoms, a 64-atom cubic cell of zincblende 3C-SiC~\cite{xie2023uncertainty}, and a monolayer MoS$_{\rm 2}$~\cite{wu2013electrical} containing 48 atoms. For each configuration, we use the DM obtained by diagonalizing $\mathbf{H}_{\rm core}$ and the converged $\mathbf{D}^\star$ as two anchors, and sample DMs through isospectral unitary rotations of the occupied subspace, covering both distant NSC electronic states and the neighborhood of the SC solution to ensure that the model learns the functional response rather than a static GS mapping. We sample 200 DMs per configuration and calculate the corresponding $v_{\rm XC}(\mathbf{r})$ on the full real-space grid using the Perdew-Burke-Ernzerhof (PBE) functional~\cite{pbe} as implemented in PySCF~\cite{pyscf}, from which 5,000 grid points are selected as supervision targets. For OOD evaluation of the CNT-trained model, we use a 192-atom CNT to assess cross-scale extrapolation; for SiC, we introduce a coherent $\Sigma$3 (111) twin-boundary supercell~\cite{wang2017sliding} of 3C-SiC to evaluate the model's applicability to defective systems; and for the MoS$_{\rm 2}$-trained model, we consider a 54-atom bilayer MoS$_{\rm 2}$ to assess transferability across structural configurations. We consider the flow in Eq.~\eqref{eq:grassmann-flow} to have reached self-consistency when its normalized Frobenius norm $\frac{\|\partial_t \mathbf{P}_t\|_F}{\sqrt{N_{\rm e}}}<10^{-5}$ remains below the threshold for several consecutive steps, and regard the model as having converged consistently across initializations if the maximum KS energy difference across converged states satisfies $\Delta E_{\rm KS}<0.1$~mHa. 

As illustrated in Fig.~\ref{fig:ood-e-band}(a)-(c), we launch the gradient flow from eight SCF initial guesses per system~\cite{init-guess}. Although errors in the learned $v_{\rm XC}\left(\mathbf{r}\right)$ could in principle introduce nonconservative components that cause $E_{\rm KS}\left[\mathbf{D}_t\right]$ to rise or diverge, $E_{\rm KS}$ decreases monotonically across all OOD trajectories (see Tab.~\ref{tab:ood}). Even starting hundreds of Hartree above the GS energy, the showcased trajectories converge to the same SC solution, suggesting that $\mathbf{D}^\star$ acts as an ideal global attractor~\cite{PhysRevLett.111.093003,PhysRevLett.123.037401} with a wide, learnable basin of attraction. Moreover, when near-degenerate orbitals induce local minima~\cite{Vaucher_2017,local-minima}, NeurFock still drives distinct starting states monotonically into competing solutions, faithfully reproducing both basins and their $78.6$~mHa connecting barrier in silicon-vacancy SiC (see SM~\cite{supp}). Despite being a dynamical variational network trained solely on $v_{\rm XC}\left(\mathbf{r}\right)$, NeurFock matches static mapping models in reconstructing band structures and charge densities~\cite{edengnn,aiden}, and reaches sub-meV errors in Hamiltonian matrix elements on par with Hamiltonian-supervised approaches~\cite{li2022deep}.

\emph{NeurFock for universal materials workflow.---}
Developing a transferable foundation model across chemically diverse materials remains a pressing challenge. To this end, we select $\sim$4,400 nonmagnetic, stable and metastable compounds ($E_{\rm hull}\leq 0.3$~eV/atom) from the Materials Project~\cite{materials-project}, spanning a broad range of chemical elements, and construct 1,000 DMs for each sample for training, while retaining the remaining settings described above for the system-specific experiments. Across this dataset, band gaps derived from NeurFock-reconstructed bands reach an MAE of 9.01~meV on unseen validation compounds; even for full band structures of unseen compounds, NeurFock achieves an MAE of only 5.00~meV over $\left[-4,4\right]$~eV. Fig.~\ref{fig:universal}(a) and (b) showcase two representative unseen compounds, S$_3$(NO)$_2$ (1.47~meV) and Ca$_2$ZnGe$_2$O$_7$ (8.79~meV), spanning the low- and high-error regimes; in both cases, the reconstructed band dispersions closely match the DFT references, demonstrating the strong generalization of universal NeurFock. Moreover, Fig.~\ref{fig:universal}(c) confirms that the learned electronic-state dynamics hold on this universal dataset, with multiple initializations converging to the same SC solution $\mathbf{D}^\star$.

\begin{figure}[t]
    \centering
    \includegraphics[width=\linewidth]{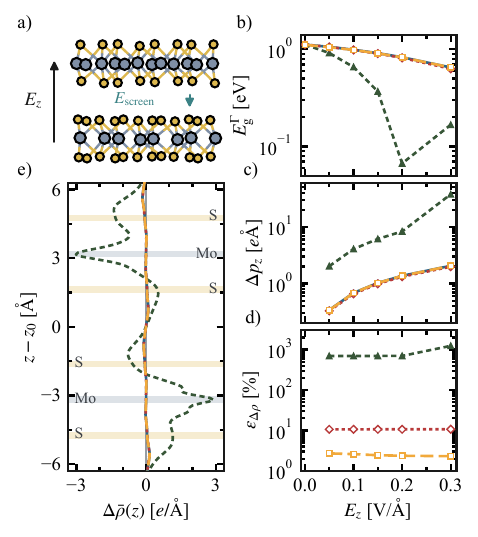}
    \caption{Comparison of NeurFock, $\mathbf{V}_{\rm XC}$-frozen SCF, ideal static model, and DFT for SC dielectric screening. (a) Schematic of bilayer MoS$_2$ generating a screening field $E_{\rm screen}$ under an external field $E_z$. (b)-(d) $\Gamma$-point band gap $E_{\rm g}^{\Gamma}$, induced dipole moment $\Delta p_z$, and field-induced charge-density error $\varepsilon_{\Delta\rho}:=\int_{\Omega}\left\vert\Delta\hat{\rho}-\Delta\rho\right\vert d\mathbf{r}/\int_{\Omega}\left\vert\Delta\rho\right\vert d\mathbf{r}$ relative to DFT as functions of $E_z$ for NeurFock (yellow dashed), $\mathbf{V}_{\rm XC}$-frozen SCF (red dotted), the ideal static mapping network (green dashed), and DFT (blue solid). (e) Field-induced planar-integrated charge-density difference $\Delta\bar{\rho}\left(z\right)$ versus $z-z_0$ at $E_z=0.3$~V/\AA, where $z_0$ denotes the bilayer center.}
    \label{fig:mos2-bi}
\end{figure}

\emph{Modeling SC dielectric screening in bilayer MoS$_\text{2}$.---}
Bilayer MoS$_\text{2}$ exhibits SC dielectric screening under an out-of-plane electric field $E_z$~\cite{mos2-sc}. In KS-DFT, this introduces a one-electron potential matrix $eE_z\boldsymbol{\delta}=eE_z\left[\langle\chi_\mu|z-z_0|\chi_\nu\rangle\right]_{\mu,\nu=1}^M$ into Eq.~\eqref{eq:fock-mat}, where $z_0$ is the reference position along the $z$-axis. The resulting deformation of the $E_{\rm KS}$ energy landscape drives the original GS toward a new SC solution. Unlike static models that predict a GS from the crystal structure without ensuring self-consistency under external fields, NeurFock intrinsically captures such field-induced SC relaxation. The universality of the XC functional established by the Hohenberg-Kohn theorem~\cite{hk-theo} allows NeurFock to apply its learned $\hat{v}_{\rm XC}(\mathbf r)$ to the field-modified energy landscape.

To confirm this, we revisit the zero-shot bilayer MoS$_\text{2}$ structure under $E_z\in\left[0,0.3\right]$~V/\AA, comparing the monolayer-trained NeurFock model against DFT and two baselines: an ideal static network performing a single diagonalization of $\mathbf F\left[\mathbf D_0^\star\right]+eE_z\boldsymbol{\delta}$ from the exact zero-field GS $\mathbf D_0^\star$, and a $\mathbf{V}_{\rm XC}$-frozen SCF baseline retaining exact SC Hartree screening $\mathbf J\left[2\mathbf D\right]$ with $\mathbf V_{\rm XC}\left[\mathbf D_0^\star\right]$ fixed. In contrast, NeurFock incorporates $eE_z\boldsymbol{\delta}$ and evolves the electronic state from $\hat{\mathbf{D}}_0$ with its dynamic $\hat{v}_{\rm XC}\left[\mathbf{D}_t\right]$ until self-consistency. As shown in Fig.~\ref{fig:mos2-bi}, the static baseline breaks down completely in the absence of electrostatic screening, whereas $\mathbf{V}_{\rm XC}$-frozen SCF still displays systematic overscreening owing to the missing XC response. NeurFock faithfully reproduces the field-dependent behavior of $\Delta\bar{\rho}\left(z\right)$, $E_{\rm g}^{\Gamma}$, and $\Delta p_z$, reducing the field-induced charge-density error by more than fourfold relative to $\mathbf{V}_{\rm XC}$-frozen SCF while maintaining virtually field-independent accuracy across the entire range (see Fig.~\ref{fig:mos2-bi}(d)). These results highlight the intrinsic transferability of NeurFock beyond both static mappings and Hartree-only self-consistency, enabling its application to more complex materials modeling scenarios.

\emph{Conclusion.---}
Returning to the question posed at the beginning, the answer is now clear: modeling the SC dynamics of electronic states with NNs is feasible. When only GS electronic structures are needed, NeurFock fulfills the same role as static models with comparable accuracy; when applied to realistic electronic responses, it achieves DFT-level fidelity on tasks inaccessible to conventional static approaches. Beyond the results presented in this Letter, it also uncovers local minima of $E_{\rm KS}$ often overlooked by standard SCF and delivers substantial speedups over SCF for complex functionals~\cite{supp}. We expect this framework's utility to extend well beyond the cases discussed here, enabling broader physical investigations and inspiring even more accurate, efficient deep-learning architectures within this paradigm.

\emph{Acknowledgements.---}
We would like to acknowledge the National Key R\&D Program of China (No. 2021YFA0718900), the National Natural Science Foundation of China (Nos. 12374096 and 92477114), and the Jiangsu Funding Program for Excellent Postdoctoral Talent for financial support. Z. Zhong thanks the Suzhou Innovation and Entrepreneurship Leading Talent Program and the Gusu Leadership Program for their support.

\emph{Data availability.---}
Data \& codes supporting this work are available on GitHub~\cite{neurfock-repo}.

\bibliographystyle{apsrev4-2}
\let\oldaddcontentsline\addcontentsline
\renewcommand{\addcontentsline}[3]{}
\bibliography{ref-lett}
\let\addcontentsline\oldaddcontentsline

\input{supp.tex}

\end{document}

%% file: supp.tex
\clearpage
\onecolumngrid
\begin{center}
\large{\textbf{Supplemental Material for \\ ``Navigating the Kohn-Sham Energy Landscape with Neural Fock Flow''}}
\end{center}

\setcounter{figure}{0}
\setcounter{table}{0}
\setcounter{equation}{0}
\setcounter{page}{1}
\renewcommand{\thefigure}{S\arabic{figure}}
\renewcommand{\thetable}{S\Roman{table}}
\renewcommand{\theequation}{S\arabic{equation}}
\setcounter{secnumdepth}{2}
\counterwithout{subsection}{section}
\setcounter{section}{0}
\setcounter{subsection}{0}
\renewcommand{\thesection}{}
\renewcommand{\thesubsection}{S\arabic{subsection}}
\renewcommand{\theHsubsection}{S\arabic{subsection}}
\makeatletter
\renewcommand{\p@subsection}{}
\renewcommand{\@seccntformat}[1]{%
  \expandafter\ifx\csname the#1\endcsname\@empty\else
    \csname the#1\endcsname.\hspace{0.5em}%
  \fi
}
\makeatother

\tableofcontents

\section{Supplementary Methodology}
\subsection{Model architecture of NeurFock}

\begin{figure}[t]
    \centering
    \includegraphics[width=\linewidth]{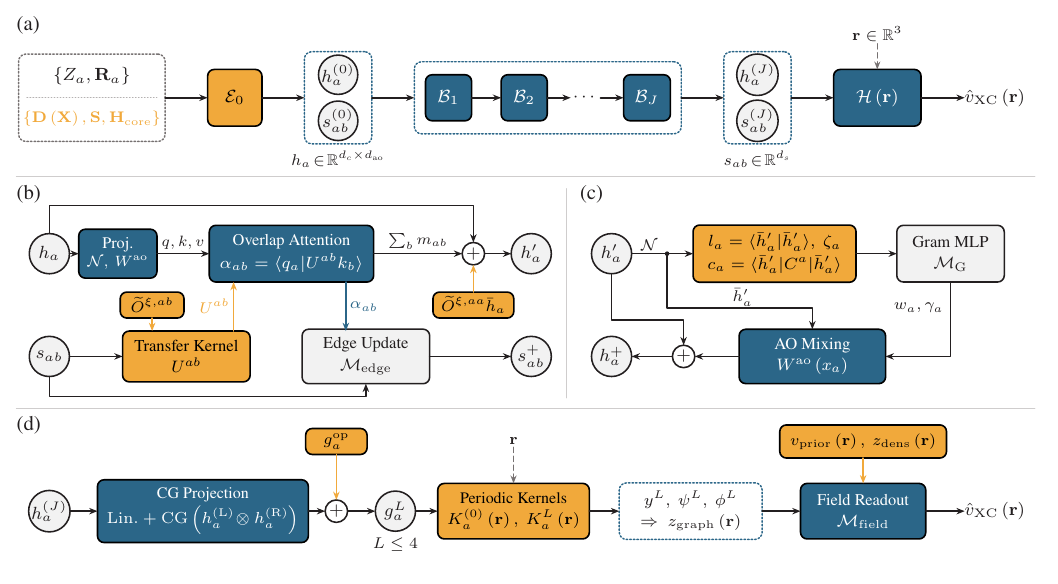}
    \caption{Model architecture of NeurFock. (a) End-to-end sparse workflow from the initial embedding $\mathcal{E}_0$ through $J$ sparse integral blocks $\left\{\mathcal{B}_1,\dots,\mathcal{B}_J\right\}$ and the real-space field readout $\mathcal{H}\left(\mathbf{r}\right)$ to $\hat{v}_{\rm XC}\left(\mathbf{r}\right)$. (b) Overlap-integral attention sublayer inside $\mathcal{B}_j$ driven by the two-center transfer kernel $U^{ab}$ and edge update $\mathcal{M}_{\rm edge}$. (c) On-site $L^2$-overlap and Coulomb Gram nonlinearity inside $\mathcal{B}_j$. (d) Atomic multipole projection and periodic real-space field readout $\mathcal{H}\left(\mathbf{r}\right)$. Blue blocks mark AO and field modules, peach blocks mark integral kernels, physical operators, and priors, gray nodes and blocks denote state variables and scalar MLPs, and dashed arrows indicate query coordinates $\mathbf{r}$.}
    \label{fig:model-arch}
\end{figure}

We design NeurFock as a single neural network (see Fig.~\ref{fig:model-arch}(a)) that takes the crystal geometry $\mathcal{M}=\left\{Z_a,\mathbf{R}_a\right\}$ together with the current electronic state $\left\{\mathbf{D},\mathbf{S},\mathbf{H}_{\rm core}\right\}$ and directly predicts the real-space XC potential $\hat v_{\rm XC}\left[\mathbf{D}\right]\left(\mathbf{r}\right)$ in physical Hartree units. The network follows a three-stage workflow: an initial embedding $\mathcal{E}_0$ constructs atomic and periodic-edge representations, a stack of $J$ sparse AO-integral blocks $\left\{\mathcal{B}_1,\dots,\mathcal{B}_J\right\}$ couples neighboring atoms via overlap-integral attention and on-site Gram nonlinearities~\cite{kl-int}, and a real-space field readout $\mathcal{H}\left(\mathbf{r}\right)$ evaluates $\hat v_{\rm XC}\left[\mathbf{D}\right]\left(\mathbf{r}\right)$ at arbitrary coordinates $\mathbf{r}\in\mathbb{R}^3$. Below, we describe each stage in order.

To keep the network cost linear in system size, we construct NeurFock on a sparse periodic radius graph. Each node corresponds to an atom $a$ in the unit cell at position $\mathbf{R}_a$, and directed edges connect $a$ to all periodic atomic images $\mathbf{R}_{b,\mathbf{L}}:=\mathbf{R}_b+\mathbf{L}$ within a cutoff $r_c$. For brevity, we omit the lattice vector $\mathbf{L}$ on edge indices $ab$, denoting the displacement by $\mathbf{R}_{ab}:=\mathbf{R}_{b,\mathbf{L}}-\mathbf{R}_a$, its distance by $R_{ab}:=\left\|\mathbf{R}_{ab}\right\|$, and its unit direction by $\hat{\mathbf{R}}_{ab}:=\mathbf{R}_{ab}/R_{ab}$, weighted by a smooth cutoff envelope $f_c\left(R_{ab}\right)$ that vanishes together with its derivatives at $r_c$~\cite{cutoff}. Since the electronic operators $\left(\mathbf{D},\mathbf{S},\mathbf{H}_{\rm core}\right)$ naturally live in the AO space, we adopt a function-centric AO representation~\cite{boa} in which each atom carries $d_c$ real-valued atomic functions expanded over $d_{\rm ao}$ locally orthonormalized AOs as
\begin{align}
    h_{am}\left(\mathbf{r}\right)=\sum_\mu h_{am\mu}\bar\chi_{a\mu}\left(\mathbf{r}\right),\quad \bar\chi_{a\mu}\left(\mathbf{r}\right):=\sum_\nu \left(\mathbf{S}_a^{-1/2}\right)_{\mu\nu}\chi_{a\nu}\left(\mathbf{r}\right),
\end{align}
where $m$ labels the feature channel, $\mu$ indexes the local basis functions on atom $a$ with angular momentum $\ell_\mu$, and $\mathbf{S}_a$ is the isolated-atom overlap matrix, organizing the atomic features into the coefficient tensor $h_a\in\mathbb{R}^{d_c\times d_{\rm ao}}$.

Starting from this representation, the embedding layer $\mathcal{E}_0$ initializes the atomic functions $h_a^{\left(0\right)}\in\mathbb{R}^{d_c\times d_{\rm ao}}$ and scalar edge features $s_{ab}^{\left(0\right)}\in\mathbb{R}^{d_s}$. Specifically, we populate the $\ell=0$ scalar shells of $h_a^{\left(0\right)}$ with elemental embeddings $e_{Z_a}$, and build $s_{ab}^{\left(0\right)}$ from multi-scale radial basis functions $\varphi_p\left(R_{ab}\right)$ and endpoint embeddings $\left(e_{Z_a},e_{Z_b}\right)$ modulated by $f_c\left(R_{ab}\right)$. To condition the network on the evolving electronic state $\mathbf{D}=\mathbf{D}\left(\mathbf{X}\right)$ without losing cell-size independence, we assemble a local set of electronic operators $\left\{O^\xi\right\}:=\left\{\mathbf{D},\mathbf{P},\tfrac{1}{2}\left(\mathbf{D}\mathbf{S}+\mathbf{S}\mathbf{D}\right),\mathbf{S},\mathbf{H}_{\rm core}\right\}$, extract only their on-site blocks $O_{\alpha\beta}^{\xi,aa}$ and sparse edge blocks $O_{\alpha\beta}^{\xi,ab}$, and transform them into the locally orthonormalized AO frame as
\begin{align}
    \widetilde O_{\mu\nu}^{\xi,ab}:=\sum_{\alpha\beta}\left(\mathbf{S}_a^{-1/2}\right)_{\mu\alpha}O_{\alpha\beta}^{\xi,ab}\left(\mathbf{S}_b^{-1/2}\right)_{\beta\nu}.
\end{align}
From these whitened blocks, we compute scalar descriptors, such as shell occupancies, local purity, bond orders, and directional multipole projections along $\hat{\mathbf{R}}_{ab}$, to enrich $h_a^{\left(0\right)}$ and $s_{ab}^{\left(0\right)}$. In parallel, a Clebsch-Gordan (CG) decomposition~\cite{cgcoeff} of $\left(O^{\xi,aa},O^{\xi,ab}\right)$ constructs an auxiliary atomic multipole feature $g_{ak\eta}^{{\rm op},L}$, which we retain as an unnormalized skip connection for the final readout.

Once initialized, the node and edge states pass through $J$ sparse integral blocks $\mathcal{B}_j$, each updating $\left(h_a,s_{ab}\right)$ in two sublayers: overlap-integral attention (see Fig.~\ref{fig:model-arch}(b)) and an on-site Gram nonlinearity (see Fig.~\ref{fig:model-arch}(c)). Passing messages between atomic functions requires reconciling distinct local frames, as neighbor $b$'s functions are expanded in atom $b$'s basis while messages are aggregated on atom $a$. To bridge the two centers, we first $L^2$-normalize the atomic functions as $\bar h_{am\mu}:=\mathcal{N}\left(h_{am\mu}\right)=h_{am\mu}/\sqrt{\sum_\nu h_{am\nu}^2+\epsilon}$ (using a small smooth amplitude floor so weak density changes are preserved) and apply radial-channel linear maps $W^{\rm ao}$ (mixing radial shells and channels within each angular momentum $\ell$) to obtain queries, keys, and values $\left(q_a,k_a,v_a\right)$. On every directed edge, we then construct a two-center transfer kernel $U_{\mu\nu}^{ab}=U_{\mu\nu}^{{\rm geo},ab}+U_{\mu\nu}^{{\rm op},ab}$ that maps functions from atom $b$'s orthonormalized basis into atom $a$'s basis, with geometric and operator-dependent contributions
\begin{align}
    U_{\mu\nu}^{{\rm geo},ab}&=f_c\left(R_{ab}\right)\sum_{L,\eta}w_{ab}^{\ell_\mu\ell_\nu L}G_{\ell_\mu\eta_\mu,\ell_\nu\eta_\nu}^{L\eta}Y_{L\eta}\left(\hat{\mathbf{R}}_{ab}\right),\\
    U_{\mu\nu}^{{\rm op},ab}&=f_c\left(R_{ab}\right)\sum_{\xi}\left(w_{\xi}^{ab}\widetilde O_{\mu\nu}^{\xi,ab}+\bar w_{\xi}^{ab}\widetilde O_{\nu\mu}^{\xi,ab}\right).
\end{align}
Here $w_{ab}^{\ell_\mu\ell_\nu L}$, $w_\xi^{ab}$, and $\bar w_\xi^{ab}$ are scalar weights predicted from $s_{ab}$, and the Gaunt/CG coupling coefficients $G_{\ell_\mu\eta_\mu,\ell_\nu\eta_\nu}^{L\eta}$ are nonzero only for $\left(-1\right)^{\ell_\mu+\ell_\nu}=\left(-1\right)^L$. Physically, $U_{\mu\nu}^{{\rm geo},ab}$ matches the angular coupling structure of a two-center AO overlap integral, while the $O^\xi=\mathbf{S}$ term in $U_{\mu\nu}^{{\rm op},ab}$ directly recovers the whitened overlap
\begin{align}
    \sum_{\alpha\beta}\left(\mathbf{S}_a^{-1/2}\right)_{\mu\alpha} S_{\alpha\beta}^{ab}\left(\mathbf{S}_b^{-1/2}\right)_{\beta\nu}.
\end{align}
Acting with $U_{\mu\nu}^{ab}$ on a neighboring function $h_b$ thus generalizes the spatial overlap projection $\int_{\mathbb{R}^3}\bar\chi_{a\mu}\left(\mathbf{r}\right)h_{bm}\left(\mathbf{r}\right)d\mathbf{r}$ to transferred coefficients $o_{abm\mu}=\sum_\nu U_{\mu\nu}^{ab}h_{bm\nu}$.

Once sender keys and values are transported into atom $a$'s basis as $\tilde k_{abm'\mu}=\sum_\nu U_{\mu\nu}^{ab}k_{bm'\nu}$ and $\tilde v_{abm'\mu}=\sum_\nu U_{\mu\nu}^{ab}v_{bm'\nu}$, the real local orthonormality of $\bar\chi_{a\mu}$ collapses the spatial overlap integral between receiver queries and transported keys directly into the AO inner product
\begin{align}
    \alpha_{abmm'}=\int_{\mathbb{R}^3}q_{am}\left(\mathbf{r}\right)\left(U^{ab}k_{bm'}\right)\left(\mathbf{r}\right)d\mathbf{r}=\sum_\mu q_{am\mu}\tilde k_{abm'\mu}.
\end{align}
Passing $\left(\alpha_{ab},s_{ab}\right)$ through a multi-layer perceptron (MLP) modulated by $f_c\left(R_{ab}\right)$ produces channel-mixing attention weights $\widetilde\alpha_{abmm'}$ and edge messages $m_{abm\mu}:=\sum_{m'}\widetilde\alpha_{abmm'}\tilde v_{abm'\mu}$. Aggregating incoming messages with a fixed, cell-size-independent normalization $\bar d^{-1/2}$ alongside direct on-site whitened operator actions and updating the edge features through $\mathcal{M}_{\rm edge}$ gives
\begin{align}
    h'_{am\mu}&=h_{am\mu}+\frac{1}{\sqrt{\bar d}}\sum_{b\in\mathcal{N}\left(a\right)}m_{abm\mu}+\sum_{\xi,m'\nu}W_{\xi,mm'}^{\rm op}\widetilde O_{\mu\nu}^{\xi,aa}\bar h_{am'\nu},\\
    s_{ab}^+&=s_{ab}+f_c\left(R_{ab}\right)\mathcal{M}_{\rm edge}\left(s_{ab},\alpha_{ab}\right).
\end{align}

Linear updates alone limit the expressive power of a neural network~\cite{nonlinear}. To introduce functional nonlinearity in the AO representation, we map the $L^2$-normalized intermediate atomic functions $\bar h'_{am\mu}:=\mathcal{N}\left(h'_{am\mu}\right)$ to the scalar on-site Gram matrices (see Fig.~\ref{fig:model-arch}(c))
\begin{align}
    l_{amm'}&=\int_{\mathbb{R}^3} d\mathbf{r}\bar h'_{am}\left(\mathbf{r}\right)\bar h'_{am'}\left(\mathbf{r}\right)=\sum_{\mu\nu}\bar h'_{am\mu}\bar h'_{am'\nu}\underbrace{\int_{\mathbb{R}^3} d\mathbf{r}\bar\chi_{a\mu}\left(\mathbf{r}\right)\bar\chi_{a\nu}\left(\mathbf{r}\right)}_{\delta_{\mu\nu}}=\sum_\mu \bar h'_{am\mu}\bar h'_{am'\mu},\label{eq:l-amm}\\
    c_{amm'}&=\sum_{\mu\nu}\bar h'_{am\mu}C_{\mu\nu}^{a}\bar h'_{am'\nu},\label{eq:c-amm}
\end{align}
where $l_{amm'}$ measures the $L^2$ overlap between feature channels and $c_{amm'}$ captures their two-electron Coulomb coupling~\cite{kl-int} via the trace-normalized isolated-atom Coulomb matrix
\begin{align}
    C_{\mu\nu}^{a}\propto\int_{\mathbb{R}^3}d\mathbf{r}d\mathbf{r}'\frac{\bar\chi_{a\mu}\left(\mathbf{r}\right)\bar\chi_{a\nu}\left(\mathbf{r}'\right)}{\left\|\mathbf{r}-\mathbf{r}'\right\|}
\end{align}
in the whitened AO basis. Together with the per-shell $L^2$ norms $\zeta_{am}^{\left(\tau\right)}:=\left(\sum_{\mu\in\tau}\left(\bar h'_{am\mu}\right)^2\right)^{1/2}$, these scalar features feed a shared Gram MLP $\mathcal{M}_{\rm G}$ that predicts input-dependent channel-mixing weights $w_{am'm}$ and per-shell gates $\gamma_{am}^{\left(\tau\right)}$. The normalized atomic functions are then mixed and passed through a radial-channel AO linear operator $W^{\rm ao}$ in the residual update
\begin{align}
    x_{am\mu}=\sum_{m'} \bar h'_{am'\mu}w_{am'm}+\gamma_{am}^{\left(\tau_\mu\right)}\bar h'_{am\mu},\quad
    h_{am\mu}^+=h'_{am\mu}+\sum_{m'\nu}W_{m\mu,m'\nu}^{\rm ao}x_{am'\nu}.
\end{align}
Stacking $J$ such integral and Gram blocks produces the refined atomic functions $h_a^{\left(J\right)}$ without constructing dense $\mathcal{O}\left(N_{\rm atom}^2\right)$ all-pair tensors.

In the final stage, the real-space readout $\mathcal{H}\left(\mathbf{r}\right)$ maps $h_a^{\left(J\right)}$ to the scalar potential at any coordinate $\mathbf{r}\in\mathbb{R}^3$ (see Fig.~\ref{fig:model-arch}(d)). We first project each atom's functions onto atomic multipoles $g_{ak\eta}^{L}$ ($L\le 4$) by combining linear projections of the AO angular shells with the quadratic orbital-pair products~\cite{boa}
\begin{align}
    \Gamma_{ak}\left(\mathbf{r}\right)=h_{ak}^{\left({\rm L}\right)}\left(\mathbf{r}\right)h_{ak}^{\left({\rm R}\right)}\left(\mathbf{r}\right),
\end{align}
where $h_{ak}^{\left({\rm L}\right)}$ and $h_{ak}^{\left({\rm R}\right)}$ are radial-channel linear projections of $h_a^{\left(J\right)}$ (with a smooth modulus applied to the $\ell=0$ scalar shells of $h^{\left({\rm R}\right)}$). Expanding $h_{ak\mu}^{\left({\rm L}\right)}h_{ak\nu}^{\left({\rm R}\right)}$ with CG coefficients generates higher-order multipoles up to $L=4$ (such as hexadecapoles from $d\times d$ pairs), which are linearly combined with the AO shell terms. We also add the unnormalized operator-encoder skip $g_{ak\eta}^{{\rm op},L}$ directly so that the readout remains sensitive to subtle density variations.

Next, to compute the potential at a query point $\mathbf{r}$, we gather all periodic atomic images $\mathbf{R}_{a,\mathbf{L}}=\mathbf{R}_a+\mathbf{L}$ within a probe cutoff $r_p$. Writing the directed displacements as $\mathbf{d}_{a\mathbf{L}}:=\mathbf{r}-\mathbf{R}_{a,\mathbf{L}}$ (with distance $d_{a\mathbf{L}}:=\left\|\mathbf{d}_{a\mathbf{L}}\right\|$ and unit vector $\hat{\mathbf{d}}_{a\mathbf{L}}:=\mathbf{d}_{a\mathbf{L}}/d_{a\mathbf{L}}$), we pre-sum over $\mathbf{L}$ to form the static periodic radial and radial-angular kernels
\begin{align}
    K_{ap}^{\left(0\right)}\left(\mathbf{r}\right):=\sum_{\mathbf{L}}\varphi_p^{\left(0\right)}\left(d_{a\mathbf{L}}\right),\quad
    K_{ap\eta}^{L}\left(\mathbf{r}\right):=\sum_{\mathbf{L}}\varphi_p^{\rm ang}\left(d_{a\mathbf{L}}\right)Y_{L\eta}\left(\hat{\mathbf{d}}_{a\mathbf{L}}\right),
\end{align}
where $\varphi_p^{\left(0\right)}$ and $\varphi_p^{\rm ang}$ are multi-scale radial basis functions multiplied by the smooth cutoff envelope $f_c$. Since every periodic image of atom $a$ carries identical atomic features, summing over $\mathbf{L}$ ahead of time turns the Atom$\to$Probe contractions into pure matrix multiplications. Contracting $\left(K_{ap}^{\left(0\right)},K_{ap\eta}^{L}\right)$ with atom-conditioned radial weights $\left(a_{akp}^L,c_{ak'p}^L,d_{ak''p}^L\right)$ and multipoles $g_{ak\eta}^L$ defines three probe-side quantities, namely direct scalar contractions $y_k^L\left(\mathbf{r}\right)$, geometric probe-centered tensor fields $\psi_{k'\eta}^L\left(\mathbf{r}\right)$, and radially transported atomic tensor fields $\phi_{k''\eta}^L\left(\mathbf{r}\right)$, given by
\begin{align}
    y_k^L\left(\mathbf{r}\right)=\sum_{a,p,\eta}a_{akp}^L K_{ap\eta}^{L}\left(\mathbf{r}\right)g_{ak\eta}^L,\quad
    \psi_{k'\eta}^L\left(\mathbf{r}\right)=\sum_{a,p}c_{ak'p}^L K_{ap\eta}^{L}\left(\mathbf{r}\right),\quad
    \phi_{k''\eta}^L\left(\mathbf{r}\right)=\sum_{a,p}d_{ak''p}^L K_{ap}^{\left(0\right)}\left(\mathbf{r}\right)g_{ak''\eta}^L.
\end{align}
From these fields, we assemble a scalar graph descriptor $z_{\rm graph}\left(\mathbf{r}\right)$ collecting $y_k^L\left(\mathbf{r}\right)$, the norms $\left\|\psi_{k'}^L\left(\mathbf{r}\right)\right\|$ and $\left\|\phi_{k''}^L\left(\mathbf{r}\right)\right\|$, cross inner products $\langle\psi^L,\phi^L\rangle$, triple contractions $\langle\psi^{\left(1\right)}\otimes\psi^{\left(1\right)},\psi^{\left(2\right)}\rangle$, and the local cutoff weight.

Finally, the readout combines $z_{\rm graph}\left(\mathbf{r}\right)$ with an atomic radial prior and local density descriptors to predict the XC potential directly in Hartree units through a fixed constant output scale (with no cell-dependent global normalization) as
\begin{align}
    \hat v_{\rm XC}\left[\mathbf{D}\right]\left(\mathbf{r}\right)&=v_{\rm prior}\left(\mathbf{r}\right)+\mathcal{M}_{\rm field}\left(z_{\rm graph}\left(\mathbf{r}\right),z_{\rm dens}\left(\mathbf{r}\right)\right)+\mathcal{M}_{\rm dens}\left(z_{\rm dens}\left(\mathbf{r}\right)\right),\quad
    v_{\rm prior}\left(\mathbf{r}\right):=\sum_{a,p} w_{Z_a,p}^{\rm atom}K_{ap}^{\left(0\right)}\left(\mathbf{r}\right).
    \label{eq:s1-readout}
\end{align}
Here $v_{\rm prior}\left(\mathbf{r}\right)$ provides a learnable element-wise atomic radial baseline, while the periodic AO basis is evaluated directly at $\mathbf{r}$ to obtain the local electron density $\rho_{\mathbf{D}}\left(\mathbf{r}\right)$, its gradient $\nabla\rho_{\mathbf{D}}\left(\mathbf{r}\right)$, the kinetic-like density $\tau_{\mathbf{D}}\left(\mathbf{r}\right):=2\sum_{\mu\nu}D_{\mu\nu}\nabla\chi_\mu\left(\mathbf{r}\right)\cdot\nabla\chi_\nu^*\left(\mathbf{r}\right)$, and angular-shell projections $\left\{\rho_{\mathbf{D}}^{\left(\ell\right)}\left(\mathbf{r}\right)\right\}$. Combining these semi-local quantities with directional scalar contractions between $\nabla\rho_{\mathbf{D}}\left(\mathbf{r}\right)$ and $\left(\psi^{\left(1\right)},\phi^{\left(1\right)},\psi^{\left(2\right)}\right)$ forms $z_{\rm dens}\left(\mathbf{r}\right)$, which feeds both the field readout MLP $\mathcal{M}_{\rm field}$ and a dedicated local-density residual branch $\mathcal{M}_{\rm dens}$. Relying solely on local cutoffs, fixed degree normalization, and direct physical energy units keeps the entire architecture strictly size-intensive across arbitrary supercells.

For each training crystal $\mathcal{M}=\left\{Z_a,\mathbf{R}_a\right\}$ (with static matrices $\mathbf{S}$ and $\mathbf{H}_{\rm core}$), we evaluate an ensemble of labeled DM states $\left\{\mathbf{D}_p\right\}$ on real-space probe points $\mathbf{r}$ with reference potentials $v_{\rm XC}^{\left(p\right)}\left(\mathbf{r}\right)$. NeurFock is trained end-to-end by minimizing
\begin{align}
    \mathcal{L}&=\mathbb{E}_{\mathcal{M},p,\mathbf{r}}\left[\left(\hat v_{\rm XC}\left[\mathbf{D}_p\right]\left(\mathbf{r}\right)-v_{\rm XC}^{\left(p\right)}\left(\mathbf{r}\right)\right)^2\right]\nonumber\\
    &\quad+\frac{1}{2}\mathbb{E}_{\mathcal{M},p\neq q,\mathbf{r}}\left[\left(\hat v_{\rm XC}\left[\mathbf{D}_p\right]\left(\mathbf{r}\right)-\hat v_{\rm XC}\left[\mathbf{D}_q\right]\left(\mathbf{r}\right)-v_{\rm XC}^{\left(p\right)}\left(\mathbf{r}\right)+v_{\rm XC}^{\left(q\right)}\left(\mathbf{r}\right)\right)^2\right],
    \label{eq:s1-loss}
\end{align}
where distinct state pairs $\left(p,q\right)$ are sampled uniformly within the same crystal to supervise both absolute potentials and state-to-state density variations.

During dynamical inference at flow time $t$, we evaluate $\hat v_{{\rm XC},t}\left(\mathbf{r}\right):=\hat v_{\rm XC}\left[\mathbf{D}_t\right]\left(\mathbf{r}\right)$ at the current state $\mathbf{D}_t$ and project it onto the AO basis via numerical quadrature on an independent converged grid $\left\{\left(\mathbf{r}_g,w_g\right)\right\}$ (distinct from the sparse training probes) as
\begin{align}
    \hat V_{\mu\nu,t}^{\rm XC}=\int_{\Omega}\chi_\mu^*\left(\mathbf{r}\right)\hat v_{{\rm XC},t}\left(\mathbf{r}\right)\chi_\nu\left(\mathbf{r}\right)d\mathbf{r}\approx\sum_g w_g\chi_\mu^*\left(\mathbf{r}_g\right)\hat v_{{\rm XC},t}\left(\mathbf{r}_g\right)\chi_\nu\left(\mathbf{r}_g\right).
\end{align}
We then assemble the neural Fock matrix $\hat{\mathbf{F}}_t$ via Eq.~\eqref{eq:fock-mat} and transform to the orthonormalized basis ($\mathbf{P}_t$ and $\tilde{\mathbf{F}}_t$). In this basis, the imaginary-time double-commutator flow of Eq.~\eqref{eq:grassmann-flow} is driven by the instantaneous anti-Hermitian generator $\delta\tilde{\mathbf{X}}_t$ in Eq.~\eqref{eq:flow-gen}, which satisfies $\left[\partial_t \mathbf{P}_t,\mathbf{P}_t\right]=\left[\mathbf{P}_t,\tilde{\mathbf{F}}_t\right]$ under idempotency $\mathbf{P}_t^2=\mathbf{P}_t$. Using the finite-step generator $\Delta\tilde{\mathbf{X}}_t$, we integrate Eq.~\eqref{eq:grassmann-flow} with the explicit second-order isospectral midpoint update~\cite{iso1,iso2}
\begin{align}
    \mathbf{P}_{t+1/2}=e^{\frac{1}{2}\Delta\tilde{\mathbf{X}}_t}\mathbf{P}_te^{-\frac{1}{2}\Delta\tilde{\mathbf{X}}_t},\quad
    \mathbf{P}_{t+1}=e^{\Delta\tilde{\mathbf{X}}_{t+1/2}}\mathbf{P}_te^{-\Delta\tilde{\mathbf{X}}_{t+1/2}},
\end{align}
where the step size $\Delta t$ is adapted to the spectral width of $\tilde{\mathbf{F}}_t$ and $\Delta\tilde{\mathbf{X}}_{t+1/2}=\Delta t\left[\mathbf{P}_{t+1/2},\tilde{\mathbf{F}}\left[\mathbf{D}_{t+1/2}\right]\right]$ is evaluated at $\mathbf{D}_{t+1/2}=\mathbf{S}^{-1/2}\mathbf{P}_{t+1/2}\mathbf{S}^{-1/2}$. Each step acts through a unitary similarity transformation, evaluated via the matrix exponential $e^{\Delta\tilde{\mathbf{X}}_{t+1/2}}$ or, for large supercells, its second-order unitary Cayley retraction $\mathbf{U}_t=\left(\mathbf{I}-\frac{1}{2}\Delta\tilde{\mathbf{X}}_{t+1/2}\right)^{-1}\left(\mathbf{I}+\frac{1}{2}\Delta\tilde{\mathbf{X}}_{t+1/2}\right)$. As a result, Hermiticity, idempotency, and electron number are preserved to machine precision throughout the flow. We note that in our current dense-matrix implementation, both the $\mathbf{S}^{\pm 1/2}$ transformation and the isospectral updates remain $\mathcal{O}\left(M^3\right)$ in the basis size $M$; the primary advantage of Eq.~\eqref{eq:grassmann-flow} lies in smooth, occupation-preserving evolution on the physical Grassmann manifold that eliminates conventional SCF mixing instabilities, as opposed to asymptotic linear scaling.

\subsection{Proving the equivariance of NeurFock}

In this section, we establish mathematically that under the Euclidean group $E\left(3\right)$ (combining global translations and $O\left(3\right)$ orthogonal transformations), NeurFock predicts a strictly invariant real-space potential $\hat v_{\rm XC}\left[\mathbf{D}\right]\left(\mathbf{r}\right)$ and consequently an equivariant potential matrix $\hat{\mathbf{V}}_{\rm XC}$ and Grassmann Fock flow, following the function-centric derivation strategy of Ref.~\cite{boa} generalized to periodic crystals, spatial inversions and rotoreflections, and electronic operator inputs.

\begin{figure}[h]
    \centering
    \includegraphics[width=.9\linewidth]{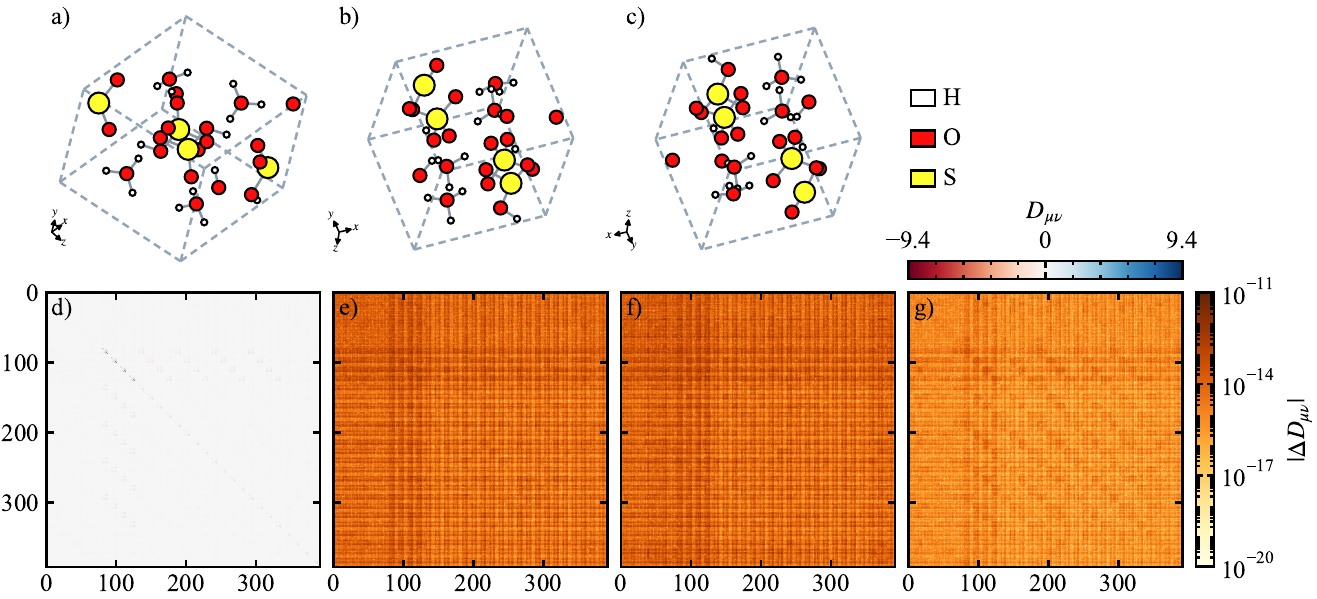}
    \caption{Illustration of the $E\left(3\right)$ equivariance of NeurFock. (a)-(c) H$_4$SO$_5$ [mp-2764889] unit cell under translation, rotation, and inversion, respectively. (d) SC DM predicted by NeurFock for the untransformed unit cell. (e)-(g) Element-wise absolute errors between the DMs predicted for (a)-(c) (transformed back to the original frame) and that in (d).}
\end{figure}

Let $\left(\mathbf{Q},\mathbf{t}_0\right)\in E\left(3\right)$ denote an arbitrary Euclidean transformation with orthogonal matrix $\mathbf{Q}\in O\left(3\right)$ ($\mathbf{Q}^\top\mathbf{Q}=\mathbf{I}_3$, $\det\mathbf{Q}=\pm 1$) and global translation $\mathbf{t}_0\in\mathbb{R}^3$, under which atomic coordinates, lattice vectors, and query points transform as $\mathbf{R}_a^{\mathbf{Q}}=\mathbf{Q}\mathbf{R}_a+\mathbf{t}_0$, $\mathbf{L}^{\mathbf{Q}}=\mathbf{Q}\mathbf{L}$, and $\mathbf{r}^{\mathbf{Q}}=\mathbf{Q}\mathbf{r}+\mathbf{t}_0$. First, note that every relative edge displacement $\mathbf{R}_{ab}=\mathbf{R}_{b,\mathbf{L}}-\mathbf{R}_a$, probe displacement $\mathbf{d}_{a\mathbf{L}}=\mathbf{r}-\mathbf{R}_{a,\mathbf{L}}$, and atom-centered orbital evaluation $\chi_{a\mu}\left(\mathbf{r}-\mathbf{R}_a\right)$ depends only on coordinate differences, so global translations $\mathbf{t}_0$ cancel out identically at every layer. Likewise, shifting any atom by a lattice vector $\mathbf{R}_a\mapsto\mathbf{R}_a+\mathbf{L}_0$ merely relabels the summation index $\mathbf{L}\mapsto\mathbf{L}-\mathbf{L}_0$ in every periodic sum, leaving all neighbor graphs, integral blocks, and periodic kernels unchanged. Without loss of generality, we therefore set $\mathbf{t}_0=\mathbf{0}$ below and prove exact $O\left(3\right)$ equivariance under $\mathbf{Q}\in O\left(3\right)$, using a superscript $\mathbf{Q}$ to denote quantities evaluated on the transformed crystal and electronic state. For any unit vector $\hat{\mathbf{u}}$, the real spherical harmonics of degree $L$ transform under $\mathbf{Q}\in O\left(3\right)$ as
\begin{align}
    Y_{L\eta}\left(\mathbf{Q}\hat{\mathbf{u}}\right)=\sum_{\eta'}\mathcal{D}_{\eta\eta'}^{L}\left(\mathbf{Q}\right)Y_{L\eta'}\left(\hat{\mathbf{u}}\right),
\end{align}
where $\mathcal{D}_{\eta\eta'}^{L}\left(\mathbf{Q}\right)$ is the real orthogonal irreducible representation matrix of degree $L$ and natural parity $\left(-1\right)^L$, satisfying $\sum_{\eta}\mathcal{D}_{\eta\eta'}^{L}\left(\mathbf{Q}\right)\mathcal{D}_{\eta\eta''}^{L}\left(\mathbf{Q}\right)=\delta_{\eta'\eta''}$ and $\mathcal{D}_{\eta\eta'}^{L}\left(\mathbf{Q}^{-1}\right)=\mathcal{D}_{\eta'\eta}^{L}\left(\mathbf{Q}\right)$. Since each local AO basis function separates into a radial factor depending only on $\left\|\mathbf{u}\right\|=\left\|\mathbf{Q}\mathbf{u}\right\|$ and a spherical harmonic $Y_{\ell_\mu\eta_\mu}\left(\hat{\mathbf{u}}\right)$, grouping the basis functions by radial-angular shell $\tau_\mu$ gives the block-diagonal transformation
\begin{align}
    \chi_{a\mu}\left(\mathbf{Q}\mathbf{u}\right)=\sum_{\mu'}\mathcal{D}_{\mu\mu'}^{a}\left(\mathbf{Q}\right)\chi_{a\mu'}\left(\mathbf{u}\right),
    \label{eq:s2-chi-trans}
\end{align}
where $\mathcal{D}_{\mu\mu'}^{a}\left(\mathbf{Q}\right)$ consists of the orthogonal blocks $\mathcal{D}_{\eta_\mu\eta_{\mu'}}^{\ell_\mu}\left(\mathbf{Q}\right)$ on each shell $\tau_\mu$ and satisfies $\sum_{\mu}\mathcal{D}_{\mu\mu'}^{a}\left(\mathbf{Q}\right)\mathcal{D}_{\mu\mu''}^{a}\left(\mathbf{Q}\right)=\delta_{\mu'\mu''}$ and $\sum_{\mu'}\mathcal{D}_{\mu\mu'}^{a}\left(\mathbf{Q}\right)\mathcal{D}_{\nu\mu'}^{a}\left(\mathbf{Q}\right)=\delta_{\mu\nu}$.

Changing the integration variable $\mathbf{r}=\mathbf{Q}\mathbf{r}'$ (with $\left|\det\mathbf{Q}\right|=1$) in the two-center overlap integral gives
\begin{align}
    S_{\mu\nu}^{ab,\mathbf{Q}}
    &=\int_{\mathbb{R}^3}d\mathbf{r}\chi_{a\mu}\left(\mathbf{r}-\mathbf{Q}\mathbf{R}_a\right)\chi_{b\nu}\left(\mathbf{r}-\mathbf{Q}\mathbf{R}_b\right)
    =\int_{\mathbb{R}^3}d\mathbf{r}'\chi_{a\mu}\left(\mathbf{Q}\left(\mathbf{r}'-\mathbf{R}_a\right)\right)\chi_{b\nu}\left(\mathbf{Q}\left(\mathbf{r}'-\mathbf{R}_b\right)\right)\nonumber\\*
    &=\sum_{\mu'\nu'}\mathcal{D}_{\mu\mu'}^{a}\left(\mathbf{Q}\right)\left(\int_{\mathbb{R}^3}d\mathbf{r}'\chi_{a\mu'}\left(\mathbf{r}'-\mathbf{R}_a\right)\chi_{b\nu'}\left(\mathbf{r}'-\mathbf{R}_b\right)\right)\mathcal{D}_{\nu\nu'}^{b}\left(\mathbf{Q}\right)
    =\sum_{\mu'\nu'}\mathcal{D}_{\mu\mu'}^{a}\left(\mathbf{Q}\right)S_{\mu'\nu'}^{ab}\mathcal{D}_{\nu\nu'}^{b}\left(\mathbf{Q}\right).
\end{align}
Setting $a=b$ with $\mathbf{R}_a=\mathbf{0}$ shows that the isolated-atom overlap matrix $\mathbf{S}_a$ satisfies
\begin{align}
    S_{a,\mu\nu}=\sum_{\mu'\nu'}\mathcal{D}_{\mu\mu'}^{a}\left(\mathbf{Q}\right)S_{a,\mu'\nu'}\mathcal{D}_{\nu\nu'}^{a}\left(\mathbf{Q}\right), 
\end{align}
so $\mathbf{S}_a$ and its inverse square root $\mathbf{S}_a^{-1/2}$ commute with $\mathcal{D}^{a}\left(\mathbf{Q}\right)$, namely
\begin{align}
    \sum_{\alpha}\left(\mathbf{S}_a^{-1/2}\right)_{\mu\alpha}\mathcal{D}_{\alpha\nu}^{a}\left(\mathbf{Q}\right)=\sum_{\alpha}\mathcal{D}_{\mu\alpha}^{a}\left(\mathbf{Q}\right)\left(\mathbf{S}_a^{-1/2}\right)_{\alpha\nu}.
\end{align}
Consequently, the locally orthonormalized basis functions $\bar\chi_{a\mu}\left(\mathbf{u}\right)=\sum_{\nu}\left(\mathbf{S}_a^{-1/2}\right)_{\mu\nu}\chi_{a\nu}\left(\mathbf{u}\right)$ transform according to Eq.~\eqref{eq:s2-chi-trans} as
\begin{align}
    \bar\chi_{a\mu}\left(\mathbf{Q}\mathbf{u}\right)
    =\sum_{\nu,\nu'}\left(\mathbf{S}_a^{-1/2}\right)_{\mu\nu}\mathcal{D}_{\nu\nu'}^{a}\left(\mathbf{Q}\right)\chi_{a\nu'}\left(\mathbf{u}\right)
    =\sum_{\mu'}\mathcal{D}_{\mu\mu'}^{a}\left(\mathbf{Q}\right)\sum_{\nu'}\left(\mathbf{S}_a^{-1/2}\right)_{\mu'\nu'}\chi_{a\nu'}\left(\mathbf{u}\right)
    =\sum_{\mu'}\mathcal{D}_{\mu\mu'}^{a}\left(\mathbf{Q}\right)\bar\chi_{a\mu'}\left(\mathbf{u}\right).
\end{align}
By the same coordinate substitution $\mathbf{r}=\mathbf{Q}\tilde{\mathbf{r}}$ and $\mathbf{r}'=\mathbf{Q}\tilde{\mathbf{r}}'$ (using $\left\|\mathbf{Q}\tilde{\mathbf{r}}-\mathbf{Q}\tilde{\mathbf{r}}'\right\|=\left\|\tilde{\mathbf{r}}-\tilde{\mathbf{r}}'\right\|$), the isolated-atom Coulomb matrix $C_{\mu\nu}^{a}$ obeys
\begin{align}
    C_{\mu\nu}^{a}
    \propto\int_{\mathbb{R}^3}d\mathbf{r}d\mathbf{r}'\frac{\bar\chi_{a\mu}\left(\mathbf{r}\right)\bar\chi_{a\nu}\left(\mathbf{r}'\right)}{\left\|\mathbf{r}-\mathbf{r}'\right\|}
    =\int_{\mathbb{R}^3}d\tilde{\mathbf{r}}d\tilde{\mathbf{r}}'\frac{\bar\chi_{a\mu}\left(\mathbf{Q}\tilde{\mathbf{r}}\right)\bar\chi_{a\nu}\left(\mathbf{Q}\tilde{\mathbf{r}}'\right)}{\left\|\tilde{\mathbf{r}}-\tilde{\mathbf{r}}'\right\|}
    =\sum_{\mu'\nu'}\mathcal{D}_{\mu\mu'}^{a}\left(\mathbf{Q}\right)C_{\mu'\nu'}^{a}\mathcal{D}_{\nu\nu'}^{a}\left(\mathbf{Q}\right),
    \label{eq:s2-coul-inv}
\end{align}
which by orthogonality of $\mathcal{D}^{a}\left(\mathbf{Q}\right)$ is equivalent to $\sum_{\mu\nu}\mathcal{D}_{\mu\mu'}^{a}\left(\mathbf{Q}\right)C_{\mu\nu}^{a}\mathcal{D}_{\nu\nu'}^{a}\left(\mathbf{Q}\right)=C_{\mu'\nu'}^{a}$.

Now consider an atomic function $h_{am}\left(\mathbf{r}\right)=\sum_{\mu}h_{am\mu}\bar\chi_{a\mu}\left(\mathbf{r}-\mathbf{R}_a\right)$. Expanding its rotated counterpart $h_{am}^{\mathbf{Q}}\left(\mathbf{r}\right):=h_{am}\left(\mathbf{Q}^{-1}\mathbf{r}\right)$ in the rotated basis $\bar\chi_{a\mu}\left(\mathbf{r}-\mathbf{Q}\mathbf{R}_a\right)$ and applying $\mathcal{D}_{\mu'\mu}^{a}\left(\mathbf{Q}^{-1}\right)=\mathcal{D}_{\mu\mu'}^{a}\left(\mathbf{Q}\right)$ gives
\begin{align}
    h_{am}^{\mathbf{Q}}\left(\mathbf{r}\right)
    =\sum_{\mu'}h_{am\mu'}\bar\chi_{a\mu'}\left(\mathbf{Q}^{-1}\left(\mathbf{r}-\mathbf{Q}\mathbf{R}_a\right)\right)
    =\sum_{\mu,\mu'}\mathcal{D}_{\mu\mu'}^{a}\left(\mathbf{Q}\right)h_{am\mu'}\bar\chi_{a\mu}\left(\mathbf{r}-\mathbf{Q}\mathbf{R}_a\right),
\end{align}
so the expansion coefficients transform equivariantly as
\begin{align}
    h_{am\mu}^{\mathbf{Q}}=\sum_{\mu'}\mathcal{D}_{\mu\mu'}^{a}\left(\mathbf{Q}\right)h_{am\mu'}.
    \label{eq:s2-h-trans}
\end{align}
Likewise, every electronic operator block $O_{\alpha\beta}^{\xi,ab}$ built from $\left\{\mathbf{D},\mathbf{P},\tfrac{1}{2}\left(\mathbf{D}\mathbf{S}+\mathbf{S}\mathbf{D}\right),\mathbf{S},\mathbf{H}_{\rm core}\right\}$ transforms covariantly as $O_{\alpha\beta}^{\xi,ab,\mathbf{Q}}=\sum_{\alpha'\beta'}\mathcal{D}_{\alpha\alpha'}^{a}\left(\mathbf{Q}\right)O_{\alpha'\beta'}^{\xi,ab}\mathcal{D}_{\beta\beta'}^{b}\left(\mathbf{Q}\right)$. Using the commutation of $\mathbf{S}_a^{-1/2}$ with $\mathcal{D}^{a}\left(\mathbf{Q}\right)$, the locally whitened operator blocks satisfy
\begin{align}
    \widetilde O_{\mu\nu}^{\xi,ab,\mathbf{Q}}
    &=\sum_{\alpha\beta}\left(\mathbf{S}_a^{-1/2}\right)_{\mu\alpha}\left(\sum_{\alpha'\beta'}\mathcal{D}_{\alpha\alpha'}^{a}\left(\mathbf{Q}\right)O_{\alpha'\beta'}^{\xi,ab}\mathcal{D}_{\beta\beta'}^{b}\left(\mathbf{Q}\right)\right)\left(\mathbf{S}_b^{-1/2}\right)_{\beta\nu}\nonumber\\*
    &=\sum_{\mu'\nu'}\mathcal{D}_{\mu\mu'}^{a}\left(\mathbf{Q}\right)\left(\sum_{\alpha'\beta'}\left(\mathbf{S}_a^{-1/2}\right)_{\mu'\alpha'}O_{\alpha'\beta'}^{\xi,ab}\left(\mathbf{S}_b^{-1/2}\right)_{\beta'\nu'}\right)\mathcal{D}_{\nu\nu'}^{b}\left(\mathbf{Q}\right)
    =\sum_{\mu'\nu'}\mathcal{D}_{\mu\mu'}^{a}\left(\mathbf{Q}\right)\widetilde O_{\mu'\nu'}^{\xi,ab}\mathcal{D}_{\nu\nu'}^{b}\left(\mathbf{Q}\right).
    \label{eq:s2-op-trans}
\end{align}

In $\mathcal{E}_0$, the distances $R_{ab}^{\mathbf{Q}}=\left\|\mathbf{Q}\mathbf{R}_{ab}\right\|=R_{ab}$ and scalar contractions of $\widetilde O^{\xi,aa}$ and $\widetilde O^{\xi,ab}$ are $O\left(3\right)$-invariant, giving $s_{ab}^{\left(0\right),\mathbf{Q}}=s_{ab}^{\left(0\right)}$. Only the $\ell=0$ shells of $h_a^{\left(0\right)}$ are populated initially, and since $\mathcal{D}^{0}\left(\mathbf{Q}\right)=1$, $h_{am\mu}^{\left(0\right)}$ satisfies Eq.~\eqref{eq:s2-h-trans}. For any coefficients $h_{am\mu}$ obeying Eq.~\eqref{eq:s2-h-trans}, the $\ell_2$-normalization factor remains strictly $O\left(3\right)$-invariant as
\begin{align}
    \sum_{\mu}\left(h_{am\mu}^{\mathbf{Q}}\right)^2
    &=\sum_{\mu}\left(\sum_{\mu'}\mathcal{D}_{\mu\mu'}^{a}\left(\mathbf{Q}\right)h_{am\mu'}\right)\left(\sum_{\mu''}\mathcal{D}_{\mu\mu''}^{a}\left(\mathbf{Q}\right)h_{am\mu''}\right)\nonumber\\*
    &=\sum_{\mu'\mu''}\underbrace{\left(\sum_{\mu}\mathcal{D}_{\mu\mu'}^{a}\left(\mathbf{Q}\right)\mathcal{D}_{\mu\mu''}^{a}\left(\mathbf{Q}\right)\right)}_{\delta_{\mu'\mu''}}h_{am\mu'}h_{am\mu''}
    =\sum_{\mu'}h_{am\mu'}^2,
\end{align}
so the normalized coefficients $\bar h_{am\mu}=\mathcal{N}\left(h_{am\mu}\right)$ also satisfy Eq.~\eqref{eq:s2-h-trans}. Furthermore, each radial-channel linear operator $W^{\rm ao}$ mixes channels and radial shells only within the same angular momentum $\ell_\mu=\ell_\nu$ using identical scalar weights across magnetic components $\eta_\mu=\eta_\nu$; it therefore commutes blockwise with $\mathcal{D}^{a}\left(\mathbf{Q}\right)$, preserving Eq.~\eqref{eq:s2-h-trans} for $\left(q_a,k_a,v_a\right)$ and for all linear projections inside $\mathcal{B}_j$ and $\mathcal{H}\left(\mathbf{r}\right)$.

Next, we verify the equivariance of the two-center transfer kernel and overlap-integral attention inside block $\mathcal{B}_j$. Assuming by induction that $h_{am\mu}$ satisfies Eq.~\eqref{eq:s2-h-trans} and $s_{ab}^{\mathbf{Q}}=s_{ab}$ at the input of $\mathcal{B}_j$, all scalar weights $w_{ab}^{\ell_\mu\ell_\nu L}$, $w_\xi^{ab}$, $\bar w_\xi^{ab}$, and $f_c\left(R_{ab}\right)$ are $O\left(3\right)$-invariant. For the geometric kernel $U_{\mu\nu}^{{\rm geo},ab}$, recall that $G_{\ell_\mu\eta_\mu,\ell_\nu\eta_\nu}^{L\eta}$ is proportional (up to an $\left(\ell_\mu,\ell_\nu,L\right)$-only factor) to the Gaunt integral
\begin{align}
    \int_{S^2}d\hat{\mathbf{u}}Y_{\ell_\mu\eta_\mu}\left(\hat{\mathbf{u}}\right)Y_{\ell_\nu\eta_\nu}\left(\hat{\mathbf{u}}\right)Y_{L\eta}\left(\hat{\mathbf{u}}\right),
\end{align}
which vanishes unless $\left(-1\right)^{\ell_\mu+\ell_\nu}=\left(-1\right)^L$. Substituting $Y_{L\eta}\left(\mathbf{Q}\hat{\mathbf{R}}_{ab}\right)=\sum_{\eta'}\mathcal{D}_{\eta\eta'}^{L}\left(\mathbf{Q}\right)Y_{L\eta'}\left(\hat{\mathbf{R}}_{ab}\right)$ and changing variables $\hat{\mathbf{u}}=\mathbf{Q}\hat{\mathbf{u}}'$ on $S^2$ gives the intertwining identity
\begin{align}
    \sum_{\eta}G_{\ell_\mu\eta_\mu,\ell_\nu\eta_\nu}^{L\eta}Y_{L\eta}\left(\mathbf{Q}\hat{\mathbf{R}}_{ab}\right)
    &=\sum_{\eta'}Y_{L\eta'}\left(\hat{\mathbf{R}}_{ab}\right)\sum_{\eta}\mathcal{D}_{\eta'\eta}^{L}\left(\mathbf{Q}^{-1}\right)G_{\ell_\mu\eta_\mu,\ell_\nu\eta_\nu}^{L\eta}\nonumber\\*
    &\propto\sum_{\eta'}Y_{L\eta'}\left(\hat{\mathbf{R}}_{ab}\right)\int_{S^2}d\hat{\mathbf{u}}Y_{\ell_\mu\eta_\mu}\left(\hat{\mathbf{u}}\right)Y_{\ell_\nu\eta_\nu}\left(\hat{\mathbf{u}}\right)Y_{L\eta'}\left(\mathbf{Q}^{-1}\hat{\mathbf{u}}\right)\nonumber\\*
    &=\sum_{\eta'}Y_{L\eta'}\left(\hat{\mathbf{R}}_{ab}\right)\int_{S^2}d\hat{\mathbf{u}}'Y_{\ell_\mu\eta_\mu}\left(\mathbf{Q}\hat{\mathbf{u}}'\right)Y_{\ell_\nu\eta_\nu}\left(\mathbf{Q}\hat{\mathbf{u}}'\right)Y_{L\eta'}\left(\hat{\mathbf{u}}'\right)\nonumber\\*
    &=\sum_{\eta_\mu',\eta_\nu'}\mathcal{D}_{\eta_\mu\eta_\mu'}^{\ell_\mu}\left(\mathbf{Q}\right)\mathcal{D}_{\eta_\nu\eta_\nu'}^{\ell_\nu}\left(\mathbf{Q}\right)\sum_{\eta'}G_{\ell_\mu\eta_\mu',\ell_\nu\eta_\nu'}^{L\eta'}Y_{L\eta'}\left(\hat{\mathbf{R}}_{ab}\right).
    \label{eq:s2-gaunt-intertwine}
\end{align}
Multiplying by the invariant factors $f_c\left(R_{ab}\right)w_{ab}^{\ell_\mu\ell_\nu L}$ and summing over $L$ gives $U_{\mu\nu}^{{\rm geo},ab,\mathbf{Q}}=\sum_{\mu'\nu'}\mathcal{D}_{\mu\mu'}^{a}\left(\mathbf{Q}\right)U_{\mu'\nu'}^{{\rm geo},ab}\mathcal{D}_{\nu\nu'}^{b}\left(\mathbf{Q}\right)$. For $U_{\mu\nu}^{{\rm op},ab}$, Eq.~\eqref{eq:s2-op-trans} implies the identical transformation law (noting that all atoms share the same padded AO shell layout so $\mathcal{D}^{a}\left(\mathbf{Q}\right)=\mathcal{D}^{b}\left(\mathbf{Q}\right)$ for the transpose term $\widetilde O_{\nu\mu}^{\xi,ab}$). Hence the total transfer kernel obeys
\begin{align}
    U_{\mu\nu}^{ab,\mathbf{Q}}=\sum_{\mu'\nu'}\mathcal{D}_{\mu\mu'}^{a}\left(\mathbf{Q}\right)U_{\mu'\nu'}^{ab}\mathcal{D}_{\nu\nu'}^{b}\left(\mathbf{Q}\right).
\end{align}
Transported keys $\tilde k_{abm'\mu}=\sum_{\nu}U_{\mu\nu}^{ab}k_{bm'\nu}$ then transform into atom $a$'s basis as
\begin{align}
    \tilde k_{abm'\mu}^{\mathbf{Q}}
    &=\sum_{\nu}\left(\sum_{\mu'\nu'}\mathcal{D}_{\mu\mu'}^{a}\left(\mathbf{Q}\right)U_{\mu'\nu'}^{ab}\mathcal{D}_{\nu\nu'}^{b}\left(\mathbf{Q}\right)\right)\left(\sum_{\nu''}\mathcal{D}_{\nu\nu''}^{b}\left(\mathbf{Q}\right)k_{bm'\nu''}\right)\nonumber\\*
    &=\sum_{\mu'\nu'\nu''}\mathcal{D}_{\mu\mu'}^{a}\left(\mathbf{Q}\right)U_{\mu'\nu'}^{ab}\delta_{\nu'\nu''}k_{bm'\nu''}
    =\sum_{\mu'}\mathcal{D}_{\mu\mu'}^{a}\left(\mathbf{Q}\right)\tilde k_{abm'\mu'},
\end{align}
and identically $\tilde v_{abm'\mu}^{\mathbf{Q}}=\sum_{\mu'}\mathcal{D}_{\mu\mu'}^{a}\left(\mathbf{Q}\right)\tilde v_{abm'\mu'}$. The overlap-integral attention scores are therefore strictly $O\left(3\right)$-invariant since
\begin{align}
    \alpha_{abmm'}^{\mathbf{Q}}
    &=\sum_{\mu}q_{am\mu}^{\mathbf{Q}}\tilde k_{abm'\mu}^{\mathbf{Q}}
    =\sum_{\mu}\left(\sum_{\mu'}\mathcal{D}_{\mu\mu'}^{a}\left(\mathbf{Q}\right)q_{am\mu'}\right)\left(\sum_{\mu''}\mathcal{D}_{\mu\mu''}^{a}\left(\mathbf{Q}\right)\tilde k_{abm'\mu''}\right)\nonumber\\*
    &=\sum_{\mu'}q_{am\mu'}\tilde k_{abm'\mu'}
    =\alpha_{abmm'}.
\end{align}
With $\left(\alpha_{ab},s_{ab}\right)$ being invariant scalars, any MLP acting on them produces invariant attention weights $\widetilde\alpha_{abmm'}^{\mathbf{Q}}=\widetilde\alpha_{abmm'}$ and updated edge features $s_{ab}^{+,\mathbf{Q}}=s_{ab}^+$. Edge messages $m_{abm\mu}=\sum_{m'}\widetilde\alpha_{abmm'}\tilde v_{abm'\mu}$ thus transform as $m_{abm\mu}^{\mathbf{Q}}=\sum_{\mu'}\mathcal{D}_{\mu\mu'}^{a}\left(\mathbf{Q}\right)m_{abm\mu'}$. For the on-site operator term in the node update, orthogonality on $\nu$ gives
\begin{align}
    \sum_{\xi,m'\nu}W_{\xi,mm'}^{\rm op}\widetilde O_{\mu\nu}^{\xi,aa,\mathbf{Q}}\bar h_{am'\nu}^{\mathbf{Q}}
    &=\sum_{\xi,m'\nu}W_{\xi,mm'}^{\rm op}\left(\sum_{\mu'\nu'}\mathcal{D}_{\mu\mu'}^{a}\left(\mathbf{Q}\right)\widetilde O_{\mu'\nu'}^{\xi,aa}\mathcal{D}_{\nu\nu'}^{a}\left(\mathbf{Q}\right)\right)\left(\sum_{\nu''}\mathcal{D}_{\nu\nu''}^{a}\left(\mathbf{Q}\right)\bar h_{am'\nu''}\right)\nonumber\\*
    &=\sum_{\mu'}\mathcal{D}_{\mu\mu'}^{a}\left(\mathbf{Q}\right)\sum_{\xi,m'\nu'}W_{\xi,mm'}^{\rm op}\widetilde O_{\mu'\nu'}^{\xi,aa}\bar h_{am'\nu'},
\end{align}
confirming that the intermediate atomic coefficients $h'_{am\mu}$ obey Eq.~\eqref{eq:s2-h-trans}. Turning to the on-site Gram nonlinearity, since $h'_{am\mu}$ and hence $\bar h'_{am\mu}=\mathcal{N}\left(h'_{am\mu}\right)$ transform according to Eq.~\eqref{eq:s2-h-trans}, evaluating the on-site $L^2$-overlap and two-electron Coulomb Gram matrices gives
\begin{align}
    l_{amm'}^{\mathbf{Q}}
    &=\sum_{\mu}\left(\sum_{\mu'}\mathcal{D}_{\mu\mu'}^{a}\left(\mathbf{Q}\right)\bar h'_{am\mu'}\right)\left(\sum_{\mu''}\mathcal{D}_{\mu\mu''}^{a}\left(\mathbf{Q}\right)\bar h'_{am'\mu''}\right)
    =\sum_{\mu'}\bar h'_{am\mu'}\bar h'_{am'\mu'}
    =l_{amm'},\\
    c_{amm'}^{\mathbf{Q}}
    &=\sum_{\mu\nu}\left(\sum_{\mu'}\mathcal{D}_{\mu\mu'}^{a}\left(\mathbf{Q}\right)\bar h'_{am\mu'}\right)C_{\mu\nu}^{a}\left(\sum_{\nu'}\mathcal{D}_{\nu\nu'}^{a}\left(\mathbf{Q}\right)\bar h'_{am'\nu'}\right)\nonumber\\*
    &=\sum_{\mu'\nu'}\bar h'_{am\mu'}\underbrace{\left(\sum_{\mu\nu}\mathcal{D}_{\mu\mu'}^{a}\left(\mathbf{Q}\right)C_{\mu\nu}^{a}\mathcal{D}_{\nu\nu'}^{a}\left(\mathbf{Q}\right)\right)}_{C_{\mu'\nu'}^{a}}\bar h'_{am'\nu'}
    =c_{amm'},
\end{align}
where we used Eq.~\eqref{eq:s2-coul-inv}. The block-diagonal structure of $\mathcal{D}^{a}\left(\mathbf{Q}\right)$ over radial-angular shells $\tau$ leaves the per-shell norms invariant, $\zeta_{am}^{\left(\tau\right),\mathbf{Q}}=\zeta_{am}^{\left(\tau\right)}$. Hence $\mathcal{M}_{\rm G}$ predicts invariant channel-mixing weights $w_{am'm}^{\mathbf{Q}}=w_{am'm}$ and per-shell gates $\gamma_{am}^{\left(\tau\right),\mathbf{Q}}=\gamma_{am}^{\left(\tau\right)}$. Since $\gamma_{am}^{\left(\tau_\mu\right)}$ is identical across all magnetic components within shell $\tau_\mu$, it commutes with $\mathcal{D}^{a}\left(\mathbf{Q}\right)$, so
\begin{align}
    x_{am\mu}^{\mathbf{Q}}
    =\sum_{m'}w_{am'm}\sum_{\mu'}\mathcal{D}_{\mu\mu'}^{a}\left(\mathbf{Q}\right)\bar h'_{am'\mu'}+\gamma_{am}^{\left(\tau_\mu\right)}\sum_{\mu'}\mathcal{D}_{\mu\mu'}^{a}\left(\mathbf{Q}\right)\bar h'_{am\mu'}
    =\sum_{\mu'}\mathcal{D}_{\mu\mu'}^{a}\left(\mathbf{Q}\right)x_{am\mu'}.
\end{align}
Applying the radial-channel linear operator $W^{\rm ao}$ and adding the residual $h'_{am\mu}$ preserves Eq.~\eqref{eq:s2-h-trans} for $h_{am\mu}^+$. By induction across all $J$ blocks, the final atomic coefficients satisfy $h_{am\mu}^{\left(J\right),\mathbf{Q}}=\sum_{\mu'}\mathcal{D}_{\mu\mu'}^{a}\left(\mathbf{Q}\right)h_{am\mu'}^{\left(J\right)}$.

Finally, we consider the multipole projection, real-space readout $\mathcal{H}\left(\mathbf{r}\right)$, and resulting Fock flow. In $\mathcal{H}\left(\mathbf{r}\right)$, the linear projections $h_{ak}^{\left({\rm L}\right)}$ and $h_{ak}^{\left({\rm R}\right)}$ obey Eq.~\eqref{eq:s2-h-trans}, and the smooth modulus acts solely on $\ell=0$ scalar shells where $\mathcal{D}^{0}\left(\mathbf{Q}\right)=1$. Contracting $h_{ak\mu}^{\left({\rm L}\right)}h_{ak\nu}^{\left({\rm R}\right)}$ with natural-parity CG coefficients (by the same $S^2$-integral intertwining relation as Eq.~\eqref{eq:s2-gaunt-intertwine}, and identically for the AO shells and operator skip $g_{ak\eta}^{{\rm op},L}$) produces atomic multipoles transforming as
\begin{align}
    g_{ak\eta}^{L,\mathbf{Q}}=\sum_{\eta'}\mathcal{D}_{\eta\eta'}^{L}\left(\mathbf{Q}\right)g_{ak\eta'}^{L}.
\end{align}
At the rotated query coordinate $\mathbf{Q}\mathbf{r}$, the periodic displacements obey $\mathbf{d}_{a\mathbf{L}}^{\mathbf{Q}}=\mathbf{Q}\mathbf{r}-\mathbf{Q}\left(\mathbf{R}_a+\mathbf{L}\right)=\mathbf{Q}\mathbf{d}_{a\mathbf{L}}$, so $d_{a\mathbf{L}}^{\mathbf{Q}}=d_{a\mathbf{L}}$ and $\hat{\mathbf{d}}_{a\mathbf{L}}^{\mathbf{Q}}=\mathbf{Q}\hat{\mathbf{d}}_{a\mathbf{L}}$. The static periodic kernels therefore satisfy
\begin{align}
    K_{ap}^{\left(0\right),\mathbf{Q}}\left(\mathbf{Q}\mathbf{r}\right)&=\sum_{\mathbf{L}}\varphi_p^{\left(0\right)}\left(d_{a\mathbf{L}}\right)=K_{ap}^{\left(0\right)}\left(\mathbf{r}\right),\\
    K_{ap\eta}^{L,\mathbf{Q}}\left(\mathbf{Q}\mathbf{r}\right)&=\sum_{\mathbf{L}}\varphi_p^{\rm ang}\left(d_{a\mathbf{L}}\right)Y_{L\eta}\left(\mathbf{Q}\hat{\mathbf{d}}_{a\mathbf{L}}\right)=\sum_{\eta'}\mathcal{D}_{\eta\eta'}^{L}\left(\mathbf{Q}\right)K_{ap\eta'}^{L}\left(\mathbf{r}\right).
\end{align}
As the atom-conditioned radial weights $\left(a_{akp}^L,c_{ak'p}^L,d_{ak''p}^L\right)$ depend solely on invariant scalar atomic norms and $\ell=0$ channels, contracting with $K_{ap}^{\left(0\right)}$ and $K_{ap\eta}^{L}$ produces invariant scalars
\begin{align}
    y_k^{L,\mathbf{Q}}\left(\mathbf{Q}\mathbf{r}\right)
    &=\sum_{a,p,\eta}a_{akp}^L\left(\sum_{\eta'}\mathcal{D}_{\eta\eta'}^{L}\left(\mathbf{Q}\right)K_{ap\eta'}^{L}\left(\mathbf{r}\right)\right)\left(\sum_{\eta''}\mathcal{D}_{\eta\eta''}^{L}\left(\mathbf{Q}\right)g_{ak\eta''}^{L}\right)\nonumber\\*
    &=\sum_{a,p,\eta'}a_{akp}^L K_{ap\eta'}^{L}\left(\mathbf{r}\right)g_{ak\eta'}^{L}
    =y_k^{L}\left(\mathbf{r}\right),
\end{align}
and equivariant probe tensor fields $\psi_{k'\eta}^{L,\mathbf{Q}}\left(\mathbf{Q}\mathbf{r}\right)=\sum_{\eta'}\mathcal{D}_{\eta\eta'}^{L}\left(\mathbf{Q}\right)\psi_{k'\eta'}^{L}\left(\mathbf{r}\right)$ and $\phi_{k''\eta}^{L,\mathbf{Q}}\left(\mathbf{Q}\mathbf{r}\right)=\sum_{\eta'}\mathcal{D}_{\eta\eta'}^{L}\left(\mathbf{Q}\right)\phi_{k''\eta'}^{L}\left(\mathbf{r}\right)$. Every norm, cross inner product $\langle\psi^L,\phi^L\rangle$, and triple contraction $\langle\psi^{\left(1\right)}\otimes\psi^{\left(1\right)},\psi^{\left(2\right)}\rangle$ in $z_{\rm graph}$ contracts $\mathcal{D}^{L}\left(\mathbf{Q}\right)$ orthogonally, so $z_{\rm graph}^{\mathbf{Q}}\left(\mathbf{Q}\mathbf{r}\right)=z_{\rm graph}\left(\mathbf{r}\right)$. Likewise, the exact AO-evaluated electron density and kinetic-like density are scalar fields satisfying $\rho_{\mathbf{D}}^{\mathbf{Q}}\left(\mathbf{Q}\mathbf{r}\right)=\rho_{\mathbf{D}}\left(\mathbf{r}\right)$ and $\tau_{\mathbf{D}}^{\mathbf{Q}}\left(\mathbf{Q}\mathbf{r}\right)=\tau_{\mathbf{D}}\left(\mathbf{r}\right)$, while the density gradient transforms as an $L=1$ natural-parity vector $\nabla\rho_{\mathbf{D}}^{\mathbf{Q}}\left(\mathbf{Q}\mathbf{r}\right)=\mathbf{Q}\nabla\rho_{\mathbf{D}}\left(\mathbf{r}\right)$; its contractions with $\left(\psi^{\left(1\right)},\phi^{\left(1\right)},\psi^{\left(2\right)}\right)$ are therefore $O\left(3\right)$-invariant, giving $z_{\rm dens}^{\mathbf{Q}}\left(\mathbf{Q}\mathbf{r}\right)=z_{\rm dens}\left(\mathbf{r}\right)$ and $v_{\rm prior}^{\mathbf{Q}}\left(\mathbf{Q}\mathbf{r}\right)=v_{\rm prior}\left(\mathbf{r}\right)$. Combining these invariances in the readout and restoring the global translation $\mathbf{t}_0$ establishes the exact $E\left(3\right)$ scalar invariance
\begin{align}
    \hat v_{\rm XC}\left[\mathbf{D}^{\mathbf{Q}}\right]\left(\mathbf{Q}\mathbf{r}+\mathbf{t}_0\right)=\hat v_{\rm XC}\left[\mathbf{D}\right]\left(\mathbf{r}\right).
    \label{eq:s2-vxc-inv}
\end{align}
Finally, projecting Eq.~\eqref{eq:s2-vxc-inv} onto the AO basis and substituting $\mathbf{r}=\mathbf{Q}\mathbf{r}'+\mathbf{t}_0$ gives
\begin{align}
    \hat V_{\mu\nu}^{{\rm XC},ab,\mathbf{Q}}
    &=\int_{\Omega^{\mathbf{Q}}}d\mathbf{r}\chi_{a\mu}\left(\mathbf{r}-\mathbf{Q}\mathbf{R}_a-\mathbf{t}_0\right)\hat v_{\rm XC}\left[\mathbf{D}^{\mathbf{Q}}\right]\left(\mathbf{r}\right)\chi_{b\nu}\left(\mathbf{r}-\mathbf{Q}\mathbf{R}_b-\mathbf{t}_0\right)\nonumber\\*
    &=\int_{\Omega}d\mathbf{r}'\chi_{a\mu}\left(\mathbf{Q}\left(\mathbf{r}'-\mathbf{R}_a\right)\right)\hat v_{\rm XC}\left[\mathbf{D}\right]\left(\mathbf{r}'\right)\chi_{b\nu}\left(\mathbf{Q}\left(\mathbf{r}'-\mathbf{R}_b\right)\right)
    =\sum_{\mu'\nu'}\mathcal{D}_{\mu\mu'}^{a}\left(\mathbf{Q}\right)\hat V_{\mu'\nu'}^{{\rm XC},ab}\mathcal{D}_{\nu\nu'}^{b}\left(\mathbf{Q}\right).
\end{align}
Since $\mathbf{H}_{\rm core}$ and $\mathbf{J}\left[2\mathbf{D}\right]$ transform identically under $\mathcal{D}\left(\mathbf{Q}\right)$, the neural Fock matrix $\hat{\mathbf{F}}_t$, its orthonormalized form $\tilde{\mathbf{F}}_t$, the anti-Hermitian generator $\delta\tilde{\mathbf{X}}_t=\left[\mathbf{P}_t,\tilde{\mathbf{F}}_t\right]dt$, and the entire Grassmann flow trajectory $\mathbf{D}_t$ are strictly $E\left(3\right)$-equivariant.

\section{Supplementary Results}

\subsection{Details on quantitative evaluation for complex OOD systems and universal dataset}

To place the system-specific OOD benchmarks and the universal materials model on a unified quantum-mechanical footing, all reference calculations employ periodic $\Gamma$-point closed-shell restricted KS (RKS) DFT under the PBE functional in \texttt{GPU4PySCF}~\cite{gpu4pyscf}, using the Gaussian \texttt{DZVP-MOLOPT-SR-GTH} basis and norm-conserving \texttt{GTH-PBE} pseudopotentials. To train NeurFock on the SC functional response across $\mathrm{Gr}\left(n,M\right)$ instead of isolated GSs, we generate an NSC state ensemble for every crystal configuration by applying isospectral orthogonal rotations $\mathbf{C}_{\rm rot}=\mathbf{C}\exp\left(\alpha\mathbf{G}\right)$ ($\mathbf{G}^\top=-\mathbf{G}$) around the $\mathbf{H}_{\rm core}$-diagonalized guess and the converged $\mathbf{D}^\star$. The sampling distribution blends broad global rotations ($72\%$ weight, $\alpha\in\left\{0.05,0.15,0.4,1.0\right\}$) spanning distant NSC regions of the manifold, gap-weighted soft-mode rotations ($21\%$ weight, scaled inversely by $\max\left(\left|\varepsilon_a-\varepsilon_i\right|,10^{-3}\right)$ with $\alpha\in\left\{0.1,0.3,1.0\right\}$) targeting low-energy excitations near the Fermi level, tight near-SC perturbations ($5\%$ weight, $\alpha=0.003$) resolving the local response around $\mathbf{D}^\star$, and occupied-subspace gauge checks ($2\%$ weight). For each sampled DM, reference GGA potentials $v_{\rm XC}\left(\mathbf{r}\right)$ are assembled in reciprocal space from the functional derivatives $\left(v_\rho,\mathbf{v}_{\nabla\rho}\right)$ via Fourier differentiation, transformed back to real space by inverse FFT to maintain exact numerical consistency with AO-basis projection, and extracted on 5,000 grid points as supervision targets.

\begin{figure}[t]
    \centering
    \includegraphics[width=\linewidth]{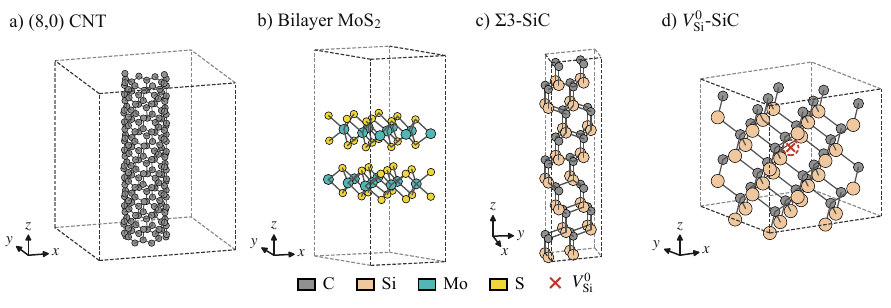}
    \caption{Zero-shot OOD test structures used to evaluate NeurFock across length-scale, dimensional, and topological extrapolation. (a)~192-atom $\left(8,0\right)$ zigzag CNT ($3\times$ axial supercell of the 64-atom training tube) with radial vacuum. (b)~54-atom $3\times 3\times 1$ 2H bilayer MoS$_2$ with interlayer spacing $c/2=6.1645$~\AA\ and $16$~\AA\ out-of-plane vacuum. (c)~64-atom coherent $\Sigma 3\left(111\right)$ twin-boundary supercell of 3C-SiC constructed along $\left[111\right]$ with $\mathrm{ABCACBAC}$ bilayer stacking. (d)~63-atom cubic 3C-SiC supercell hosting a neutral silicon vacancy $V_{\rm Si}^0$ at the cell center (red cross inside the dashed red circle). Dashed lines mark the periodic simulation cells, bottom-left triads indicate Cartesian orientations $\left(x,y,z\right)$, and the bottom legend identifies atomic species (C in gray, Si in beige, Mo in teal, S in yellow) and the $V_{\rm Si}^0$ vacancy site.}
    \label{fig:ood-struc}
\end{figure}

For the system-specific OOD benchmarks, each training family starts from an equilibrium small cell and generates 200 thermally perturbed frames via uniform random Cartesian displacements within $\pm 0.10$~\AA. These frames are partitioned into 120 training, 40 validation, and 40 test configurations, with 200 Grassmann states sampled per frame and 5,000 real-space $v_{\rm XC}\left(\mathbf{r}\right)$ points per state. The three training families consist of a 64-atom $1\times 1\times 2$ $\left(8,0\right)$ CNT ($M=832$, 15~\AA\ radial vacuum), a 48-atom $4\times 4\times 1$ monolayer MoS$_2$ ($M=832$, 16~\AA\ vacuum), and a 64-atom $2\times 2\times 2$ pristine cubic 3C-SiC cell ($a=4.3794$~\AA, $M=832$). Without retraining, these models are evaluated directly on four distinct OOD test geometries (see Fig.~\ref{fig:ood-struc}): a $3\times$ axially extended 192-atom CNT, a 54-atom 2H bilayer MoS$_2$, a 64-atom coherent $\Sigma 3\left(111\right)$ twin-boundary 3C-SiC supercell, and a 63-atom SiC-$V_{\rm Si}^0$ point-defect supercell carrying a $D_{2d}$ breathing distortion around the vacancy.

\begin{table}[t]
\centering
\caption{Full six-metric SC evaluation of NeurFock across the four zero-shot OOD structures under PBE. $\mathbf{H}$ MAE denotes the elementwise Hamiltonian matrix MAE evaluated at the converged neural DM, $\varepsilon_E$ denotes the per-atom KS total-energy error relative to DFT, and periodic band structures are aligned by a single constant potential-zero shift. $\Delta E_{\rm g}$ gives the signed band-gap error, and $\Delta E_{\rm KS}$ denotes the maximum KS energy difference across converged states launched from eight initial guesses (all $8/8$ trajectories descend monotonically with $0\%$ rising steps).}
\label{tab:ood-full6}
\setlength{\tabcolsep}{3.6pt}
\begin{tabular}{lcccccccc}
\toprule
System & $N_{\rm at}/M$ & DM MAE & $\mathbf{H}$ MAE & $\varepsilon_\rho$ & $\varepsilon_E$ & Force MAE & Band MAE [meV] & $\Delta E_{\rm g}$ / $\Delta E_{\rm KS}$ \\
 & & & [meV] & [\%] & [meV/atom] & [meV/\AA] & $\left[-2,2\right]/\left[-4,4\right]$ & [meV] / [mHa] \\
\midrule
$\left(8,0\right)$ CNT & 192 / 2496 & $1.96\times 10^{-6}$ & 0.03 & 0.021 & 0.01 & 0.68 & 0.21 / 0.45 & $-0.5$ / 0.0016 \\
Bilayer MoS$_2$ & 54 / 936 & $3.38\times 10^{-5}$ & 0.20 & 0.065 & 0.23 & 2.82 & 1.66 / 1.14 & $-10.9$ / 0.0012 \\
$\Sigma 3$-SiC & 64 / 832 & $5.83\times 10^{-6}$ & 0.04 & 0.031 & 0.01 & 1.04 & 0.66 / 0.60 & $+0.1$ / 0.0006 \\
SiC-$V_{\rm Si}^0$ & 63 / 819 & $9.73\times 10^{-6}$ & 0.15 & 0.025 & 0.02 & 1.71 & 1.53 / 0.99 & $-1.3$ / 2.1115$^*$ \\
\botrule
\multicolumn{9}{l}{\footnotesize $^*$Spread of NeurFock-converged energies across two distinct local minima (see Sec.~\ref{sec:minimal}).}
\end{tabular}
\end{table}

We evaluate converged SC states across six physical observables: DM MAE, Hamiltonian matrix MAE, charge-density error $\varepsilon_\rho$, per-atom total energy error $\varepsilon_E$, atomic force MAE, and periodic band-structure MAE over $\left[-2,2\right]$ and $\left[-4,4\right]$~eV, supplemented by the band-gap error and eight-initialization energy spread $\Delta E_{\rm KS}$ (see Tab.~\ref{tab:ood-full6}). Total KS energies and atomic forces are obtained by evaluating the analytic DFT energy and force expressions once at the converged neural DM $\hat{\mathbf{D}}^\star$. Across length-scale, dimensional, and defect-topology extrapolation, NeurFock consistently achieves sub-meV Hamiltonian precision, accurate atomic forces, and faithful band dispersions while maintaining strictly monotonic energy descent across all eight initial guesses. On the three single-basin benchmarks, every trajectory converges to the same SC GS within micro-Hartree spread. By contrast, the SiC-$V_{\rm Si}^0$ point defect presents a particularly intriguing case: its larger energy spread reflects the spontaneous discovery of two distinct, physically genuine local SC minima on the KS energy landscape, a remarkable phenomenon that we analyze in detail in Sec.~\ref{sec:minimal}.

Following Ref.~\cite{deeph-r}, we construct a universal dataset of nonmagnetic closed-shell inorganic crystals from the Materials Project spanning 24 main-group and transition-metal elements (H, Li, Be, B, C, N, O, F, Na, Mg, Al, Si, P, S, Cl, K, Ca, Cu, Zn, Ga, Ge, As, Se, Br). Candidate structures pass a multi-stage filter requiring thermodynamic stability or metastability ($E_{\rm hull}\le 0.3$~eV/atom), $2\le N_{\rm at}\le 60$ atoms per cell, full site occupancy ($1.0$), nondegenerate lattices with atomic volume below $100$~\AA$^3$/atom, explicit nonmagnetic ordering, and an even total valence-electron count. After fingerprint deduplication by chemical formula, site count, and volume per atom, the 4,447 unique crystals are split by crystal identity into 4,254 training crystals and 193 held-out validation crystals. For each training crystal, 1,000 Grassmann states are sampled under the same orthogonal rotation protocol with 5,000 real-space $v_{\rm XC}\left(\mathbf{r}\right)$ supervision points per state.

\begin{table}[h]
\centering
\caption{Full six-metric SC evaluation of the universal NeurFock model on the unseen validation crystals from the curated Materials Project dataset, together with the band-gap error $\left|\Delta E_{\rm g}\right|$.}
\label{tab:univ-full6}
\setlength{\tabcolsep}{8pt}
\begin{tabular}{lcc}
\toprule
Metric & Median & Mean \\
\midrule
DM MAE & $5.64\times 10^{-5}$ & $1.05\times 10^{-4}$ \\
Hamiltonian MAE [meV] & 0.29 & 0.63 \\
Charge-density error $\varepsilon_\rho$ [\%] & 0.066 & 0.083 \\
Total KS energy error $\varepsilon_E$ [meV/atom] & 0.15 & 0.99 \\
Atomic force MAE [meV/\AA] & 5.61 & 9.75 \\
Band MAE $\in \left[-2,2\right] / \left[-4,4\right]$~eV [meV] & 2.04 / 2.39 & 3.98 / 5.00 \\
Band-gap error $\left|\Delta E_{\rm g}\right|$ [meV] & 5.52 & 9.01 \\
\botrule
\end{tabular}
\end{table}

The complete SC six-metric benchmark on the unseen validation crystals is summarized in Tab.~\ref{tab:univ-full6}. Across broad chemical diversity, the universal model sustains sub-meV Hamiltonian precision together with accurate charge densities, forces, and band dispersions; over $90\%$ of the validation crystals fall within $1$~meV/atom in total energy, bringing even the mean error below the $1$~meV/atom chemical-accuracy benchmark. Across the unseen validation set, NeurFock attains $R^2=0.9999$ in band gap (RMSE $16.10$~meV), confirming faithful transferability of the learned SC dynamics across chemical space.

\subsection{Efficiency and accuracy of NeurFock for complex systems and functionals}
\label{sec:hse}

\begin{figure}[b]
    \centering
    \includegraphics[width=.7\linewidth]{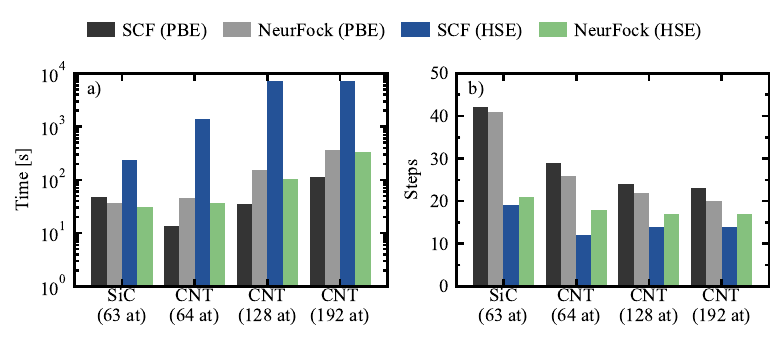}
    \caption{Computational efficiency of NeurFock and SCF. (a) Runtime comparison between both methods across four test configurations under different functionals. (b) Number of SCF iterations versus Riemannian gradient-flow steps of NeurFock.}
    \label{fig:time-bars}
\end{figure}

As an iterative model, NeurFock operates under a fundamentally different paradigm from end-to-end mapping networks, rendering a direct efficiency comparison between them inappropriate. Instead, we benchmark NeurFock against \texttt{GPU4PySCF} on a single NVIDIA Tesla A100 Ampere 40~GB NVLink GPU across the PBE and Heyd-Scuseria-Ernzerhof (HSE)~\cite{hse} functionals. The test suite comprises a 63-atom 3C-SiC supercell containing a neutral silicon vacancy ($V_{\rm Si}^0$) alongside $\left(8,0\right)$ zigzag single-walled CNTs of 64, 128, and 192 atoms, with the resulting runtimes and iteration counts summarized in Fig.~\ref{fig:time-bars}.

Comparing the two functionals reveals a striking crossover along Jacob's Ladder~\cite{PhysRevLett.91.146401}: whereas the cost of conventional DFT escalates sharply with functional complexity, NeurFock maintains a nearly constant per-step overhead. Under the semilocal PBE functional, NeurFock exhibits a longer total runtime than \textit{ab initio} SCF on most configurations, as shown in Fig.~\ref{fig:time-bars}(a). This behavior is readily understood from the form of the potential itself. In PBE, $v_{\rm XC}^{\rm PBE}\left(\mathbf{r}\right)$ is an explicit analytic function of the local quantities $\left(\rho,\nabla\rho\right)$, requiring only tens of scalar operations per grid point and thus executing in tens of milliseconds over million-point grids on GPU. For CNT-128, this achieves a rapid SCF pace of 1.48~s/step and 35.5~s in total. By contrast, NeurFock evaluates an $E\left(3\right)$-equivariant real-space field readout across the entire grid, an operation that accounts for $54\%$ to $82\%$ of its per-step cost and outweighs the inexpensive analytic PBE evaluation.

Conversely, stepping up to the range-separated hybrid HSE functional completely inverts this runtime hierarchy. Conventional DFT must explicitly construct the nonlocal short-range exact exchange through four-center electron-repulsion integral (ERI)~\cite{eri} contractions summed over periodic images. Even with GPU-accelerated routines in \texttt{GPU4PySCF}, upgrading from PBE to HSE inflates the SCF runtime by $4.9\times$ to $202.9\times$; for CNT-128, the per-step cost jumps from 1.48~s to 514.6~s, driving the total runtime from 35.5~s to 7,204.7~s. In NeurFock-HSE, we instead decompose the neural Fock operator as
\begin{equation}
    \hat{\mathbf{F}}^{\rm HSE}\left[\mathbf{D}\right] = \mathbf{H}_{\rm core} + \mathbf{J}\left[2\mathbf{D}\right] + \hat{\mathbf{V}}_{\rm SL}\left[\mathbf{D}\right] + \hat{\mathbf{X}}_{\rm SR}\left[\mathbf{D}\right],
\end{equation}
where the semilocal branch $\hat{\mathbf{V}}_{\rm SL}\left[\mathbf{D}\right]$ retains the exact architecture of PBE NeurFock, while the nonlocal short-range exchange branch $\hat{\mathbf{X}}_{\rm SR}\left[\mathbf{D}\right]$ is a three-layer $E\left(3\right)$-equivariant graph network ($r_c=5.0$~\AA) that predicts atomic-pair exchange blocks via CG tensor couplings and enforces Hermiticity through explicit block symmetrization. Both branches are trained exclusively on small reference cells (64-atom bulk 3C-SiC and 64-atom CNT) before zero-shot evaluation on the vacancy defect and extended nanotubes. By bypassing four-center ERIs and auxiliary fitting bases, $\hat{\mathbf{X}}_{\rm SR}\left[\mathbf{D}\right]$ scales linearly as $\mathcal{O}\left(N_{\rm edge}\right)=\mathcal{O}\left(N\right)$ and adds only 0.25 to 0.70~s/step (see Tab.~\ref{tab:hse-breakdown}), accounting for merely $4.0\%$ to $8.1\%$ of the total runtime on CNT-128 and CNT-192.

As quantified in Fig.~\ref{fig:time-bars}(a) and (b), the resulting end-to-end wall-clock acceleration under HSE follows from
\begin{equation}
    \mathrm{Speedup}_{\rm e2e} = \frac{t_{\rm step}^{\rm SCF}}{t_{\rm step}^{\rm NF}} \times \frac{N_{\rm cyc}^{\rm SCF}}{N_{\rm cyc}^{\rm NF}} \in \left[7.7\times,\, 69.1\times\right],
\end{equation}
driven primarily by a $10.3\times$ to $96.4\times$ per-step speedup while converging in comparable step counts to exact HSE SCF ($17$--$21$ steps versus $12$--$19$ SCF cycles). Notably, the convergence behavior reflects the underlying electronic structure: in narrow-gap or defective systems such as SiC-$V_{\rm Si}^0$, PBE underestimates the band gap~\cite{sun2024theoretical} and induces charge sloshing~\cite{Kim_2020}, requiring 41 steps (36.5~s) to converge, whereas opening the gap under HSE improves fixed-point conditioning and cuts HSE NeurFock to 21 steps (30.3~s), making it faster even than its PBE counterpart.

System dimensionality further amplifies this crossover. For compact 3D bulk SiC-$V_{\rm Si}^0$, \texttt{GPU4PySCF} leverages Gaussian density fitting, keeping the HSE-to-PBE overhead at $4.9\times$ and delivering a $7.7\times$ speedup for NeurFock. In low-dimensional CNTs surrounded by large vacuum regions, however, auxiliary-basis memory constraints force \texttt{GPU4PySCF} to fall back on real-space JK contractions, inflating the HSE-to-PBE runtime by $63.6\times$ to $202.9\times$. Since NeurFock's sparse exchange branch acts exclusively on physical atomic-neighbor edges, its cost remains independent of vacuum volume (at most 0.7~s/step), enabling end-to-end speedups of $22.4\times$ to $69.1\times$. Taken together, these results highlight a defining computational advantage of neural Fock operators: decoupling SC cost from functional complexity along Jacob's Ladder. This property points naturally toward accelerating higher-rung electronic-structure methods, including double-hybrid functionals, RPA, and nonlocal self-energies.

Crucially, these speedups are achieved while maintaining high SC accuracy across all four benchmark systems (see Tab.~\ref{tab:hse-acc}). On the carbon nanotubes, NeurFock-HSE maintains sub-meV to meV Hamiltonian accuracy and consistent band dispersions with no accuracy degradation under $2\times$ and $3\times$ zero-shot length extrapolation. On the zero-shot SiC-$V_{\rm Si}^0$ point defect, NeurFock-HSE converges cleanly into the same SC basin as exact HSE06 DFT and reproduces the exchange-driven in-gap $t_2$ defect splitting. The per-step latency breakdown across all computational stages is summarized in Tab.~\ref{tab:hse-breakdown}.

\begin{table}[t]
\centering
\caption{Self-consistent accuracy and wall-clock speedup of NeurFock-HSE relative to exact \texttt{GPU4PySCF} HSE06 across all four test configurations (45~Ha grid cutoff, SAD initial guess, commutator tolerance $10^{-5}$). $\mathbf{H}_{\rm end}$ MAE denotes the elementwise error of the converged neural Fock matrix, and $\Gamma$-Band MAE is evaluated over $\left[-4,4\right]$~eV.}
\label{tab:hse-acc}
\begin{tabular*}{\linewidth}{@{\extracolsep{\fill}}lccccccc@{}}
\toprule
System & $N_{\rm at}/M$ & Speedup & DM MAE & $\mathbf{H}_{\rm end}$ MAE & $\varepsilon_\rho$ & $\Gamma$-Band MAE & $\Delta E_{\rm g}^\Gamma$ \\
 & & & & [meV] & [\%] & [meV] & [meV] \\
\midrule
SiC-$V_{\rm Si}^0$ & 63 / 819 & $7.7\times$ & $9.00\times 10^{-5}$ & 2.51$^*$ & 0.170 & 19.61 & $-55.0$ \\
CNT-64 & 64 / 832 & $37.7\times$ & $1.59\times 10^{-5}$ & 0.31$^*$ & 0.031 & 2.85 & $+6.6$ \\
CNT-128 & 128 / 1664 & $69.1\times$ & $1.86\times 10^{-5}$ & 0.89$^*$ & 0.084 & 6.22 & $-23.5$ \\
CNT-192 & 192 / 2496 & $22.4\times$ & $1.45\times 10^{-5}$ & 0.61$^*$ & 0.085 & 6.72 & $-25.1$ \\
\botrule
\end{tabular*}\par
\smallskip
\parbox{\linewidth}{\footnotesize\raggedright
  $^*$\,Single-step exact HSE06 $\mathbf{H}$ MAE / $\varepsilon_E$ at $\hat{\mathbf{D}}^\star$: $1.53$~meV / $1.13$~meV/atom (SiC-$V_{\rm Si}^0$);\\
  $0.05$ / $0.05$ (CNT-64); $0.08$ / $0.18$ (CNT-128); $0.05$ / $0.18$ (CNT-192).
}
\end{table}

\begin{table}[t]
\centering
\caption{Per-step wall-clock latency breakdown (ms/step) and GPU memory usage of NeurFock on a single NVIDIA A100 40~GB GPU across PBE and HSE06.}
\label{tab:hse-breakdown}
\setlength{\tabcolsep}{4.2pt}
\begin{tabular}{llcccccccc}
\toprule
System & Mode & Hartree & $E\left(3\right)$ GNN & Field readout & AO projection & $\hat{\mathbf{X}}_{\rm SR}$ & DM update & Total & Memory [GB] \\
\midrule
SiC-$V_{\rm Si}^0$ & PBE & 13.7 & 40.9 & 528.7 & 30.1 & $-$ & 134.0 & 747.9 & 4.46 \\
SiC-$V_{\rm Si}^0$ & HSE & 14.4 & 41.7 & 538.4 & 30.2 & 364.2 & 214.8 & 1204.3 & 4.46 \\
CNT-64 & PBE & 23.2 & 40.2 & 1134.3 & 59.5 & $-$ & 125.8 & 1383.5 & 8.43 \\
CNT-64 & HSE & 24.1 & 42.0 & 1088.3 & 59.8 & 254.1 & 241.7 & 1710.5 & 8.00 \\
CNT-128 & PBE & 104.5 & 54.4 & 4002.4 & 334.2 & $-$ & 1290.1 & 5788.2 & 18.64 \\
CNT-128 & HSE & 106.0 & 48.5 & 3594.7 & 319.7 & 430.1 & 834.0 & 5335.7 & 18.35 \\
CNT-192 & PBE & 2367.1 & 54.4 & 8295.4 & 2757.7 & $-$ & 1793.5 & 15277.6 & 21.94 \\
CNT-192 & HSE & 2582.2 & 58.0 & 8548.9 & 2917.1 & 701.7 & 2652.5 & 17469.6 & 21.92 \\
\botrule
\end{tabular}
\end{table}

\subsection{Capturing local minima in the KS energy landscape of SiC-$V_{\rm Si}^0$ with NeurFock}
\label{sec:minimal}

\begin{figure}[h]
    \centering
    \includegraphics[width=.9\linewidth]{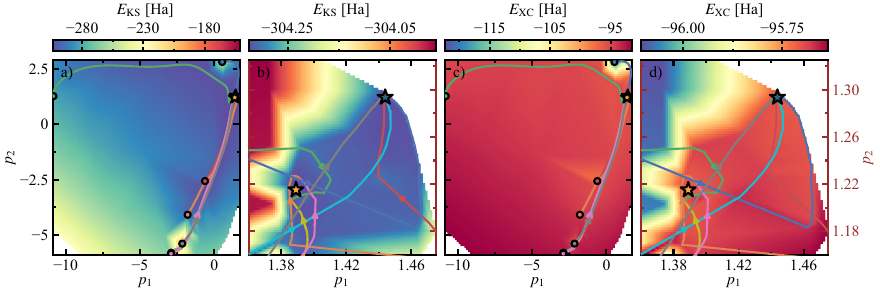}
    \caption{Energy landscapes of SiC-$V_{\rm Si}^0$. (a) and (c) show the $E_{\rm KS}$ and $E_{\rm XC}$ landscapes projected onto the top two principal components, while (b) and (d) present magnified views around the two SC solutions. The blue star denotes the GS solution calculated by SCF, whereas the yellow star marks a local minimum spontaneously uncovered by NeurFock. Trajectory colors distinguish the initial guesses: red for MINAO~\cite{ICLR2026_84fb08ae}; blue for Core~\cite{ICLR2026_84fb08ae}; orange for SAD (superposition of atomic densities)~\cite{sad}; green for H\"uckel~\cite{LEE201524}; cyan, yellow-green, and pink for charge-density-wave guesses (CDW-$x$, CDW-$y$, and CDW-$z$)~\cite{10.1063/1.454654}; and gray for the quadrupole-biased guess (Quad-$z$)~\cite{PhysRevB.96.045109}. This color scheme is used for all trajectories throughout this work.}
    \label{fig:vsi-energy-zoom}
\end{figure}

In the pristine and planar-defect systems examined in the main text, trajectories launched from all eight initial guesses funnel smoothly into a single SC GS on $\mathrm{Gr}\left(n,M\right)$. Introducing a neutral silicon vacancy into a 63-atom cubic 3C-SiC supercell (SiC-$V_{\rm Si}^0$, $N_{\rm e}=2n=252$) qualitatively transforms this landscape, as nonlinear SCF equations can host multiple competing stationary points~\cite{10.1021/acs.jctc.1c01089,10.1021/acs.jctc.4c01404}. Remarkably, even though the NeurFock model evaluated here is trained exclusively on thermally perturbed bulk 3C-SiC without any vacancy configurations, learning $v_{\rm XC}\left(\mathbf{r}\right)$ across NSC electronic states enables it to recover the multi-basin energy landscape directly (see Fig.~\ref{fig:vsi-energy-zoom}). On the global $E_{\rm KS}$ and $E_{\rm XC}$ landscapes (Fig.~\ref{fig:vsi-energy-zoom}(a) and (c)), all eight trajectories descend monotonically over tens to hundreds of Hartree into the same low-energy valley; magnifying this valley (Fig.~\ref{fig:vsi-energy-zoom}(b) and (d)) exposes a sharp bifurcation into two distinct SC attractors. Four initializations (MINAO, Core, CDW-$x$, and Quad-$z$) relax onto the lower-energy GS solution obtained by conventional single-start SCF, denoted Basin~B ($\mathbf{D}_B^\star$, $\mathbf{P}_B^\star$), whereas the remaining four (SAD, H\"uckel, CDW-$y$, and CDW-$z$) spontaneously uncover a second, slightly higher-energy local minimum overlooked by single-start SCF, denoted Basin~A ($\mathbf{D}_A^\star$, $\mathbf{P}_A^\star$). Preserving the separation between both branches without collapsing them onto an averaged state raises two fundamental questions: whether both attractors correspond to genuine, locally stable minima of the exact KS functional, and what microscopic electronic mechanism drives this bistability.

\begin{figure}[t]
    \centering
    \includegraphics[width=\linewidth]{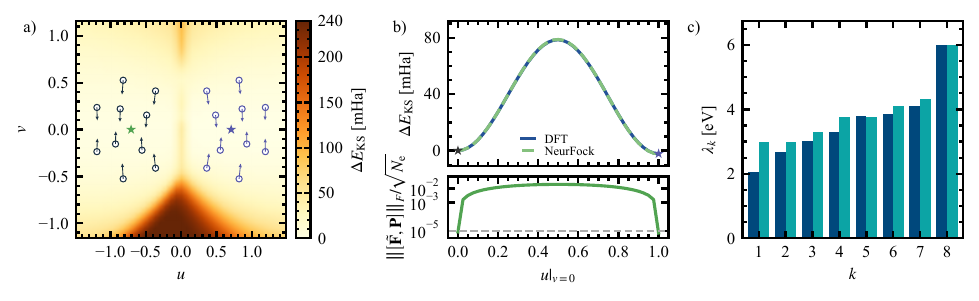}
    \caption{Two-basin KS energy landscape and orbital stability of SiC-$V_{\rm Si}^0$. (a)~Cross-section of the exact DFT $\Delta E_{\rm KS}$ surface (relative to the lower basin energy) on the Grassmann-projected plane $\left(u,v\right)$ centered at the midpoint of $\mathbf{P}_A^\star$ and $\mathbf{P}_B^\star$, where $u$ follows the normalized inter-basin vector ${\left(\mathbf{P}_B^\star-\mathbf{P}_A^\star\right)}/{L}$ ($L=1.415$) and $v$ is the leading orthogonal principal direction of the converged trajectories. Stars mark Basin~A (green, at $u=-L/2$) and Basin~B (purple, at $u=+L/2$); open circles and arrows denote ten dispersed probe states around each basin and their projected NeurFock Riemannian descent vectors (dark navy for Basin~A, purple for Basin~B). (b)~Top: exact DFT energy profile $\Delta E_{\rm KS}$ (blue solid curve, relative to Basin~A) and NeurFock tangential gradient path integral (green dashed curve) along the Grassmann geodesic $u|_{v=0}\in\left[0,1\right]$ connecting Basin~A (black star) to Basin~B (purple star). Bottom: normalized commutator residual $\left\|\left[\tilde{\mathbf{F}},\mathbf{P}\right]\right\|_F/\sqrt{N_{\rm e}}$ along the same geodesic (green solid curve), with the gray dashed line marking the $10^{-5}$ self-consistency threshold. (c)~Lowest eight eigenvalues $\lambda_k$ of the exact DFT active-space Riemannian electronic Hessian ($12\times 12$ occupied-virtual tangent space) evaluated at Basin~A (dark blue) and Basin~B (teal).}
    \label{fig:minimal-1}
\end{figure}

To verify the physical validity of both attractors, we map the exact DFT energy surface in the neighborhood of $\mathbf{D}_A^\star$ and $\mathbf{D}_B^\star$ directly on $\mathrm{Gr}\left(n,M\right)$ (see Fig.~\ref{fig:minimal-1}(a)). The two solutions occupy well-separated potential wells ($L=\left\|\mathbf{P}_B^\star-\mathbf{P}_A^\star\right\|_F=1.415$) governed by clean local basin dynamics: around each minimum, every projected NeurFock descent vector points strictly inward toward its respective attractor, aligning with the exact DFT Riemannian steepest-descent field to a median cosine similarity of $1.00000$. Along the exact Grassmann geodesic $\mathbf{P}\left(t\right)$ ($t\in\left[0,1\right]$) connecting the two basins, exact DFT reveals a pronounced electronic barrier of $78.55\text{ mHa}$ ($2.14\text{ eV}$) separating Basin~A from the lower-energy Basin~B (see Fig.~\ref{fig:minimal-1}(b)). Integrating NeurFock's tangential Riemannian gradient along this geodesic gives the neural energy profile
\begin{equation}
    \Delta E_{\rm NF}\left(t\right) = 2\int_0^t {\rm Tr}\left(\tilde{\mathbf{F}}\left[\mathbf{D}\left(t'\right)\right]\frac{d\mathbf{P}\left(t'\right)}{dt'}\right)dt',
\end{equation}
which reproduces the full DFT barrier to within $0.21\text{ mHa}$ ($78.76\text{ mHa}$) while faithfully capturing the subtle inter-basin energy offset ($-2.42\text{ mHa}$, or $-65.8\text{ meV}$, in exact DFT), with the commutator residual dropping below $10^{-5}$ at both stationary points.

Following the geometric classification of SCF stationary points by their electronic Hessian spectrum~\cite{10.1021/acs.jctc.1c01089}, we evaluate the exact DFT Riemannian Hessian within the active occupied-virtual tangent space ($12\times 12$ dimensions). Every eigenvalue is strictly positive at both solutions (see Fig.~\ref{fig:minimal-1}(c)), with lowest eigenvalues $\lambda_{\min}=2.05\text{ eV}$ at Basin~A and $3.00\text{ eV}$ at Basin~B, corroborated by positive NeurFock geodesic curvatures at both endpoints. Neither state is a saddle point or numerical stagnation; both represent genuine, strictly stable local minima (Hessian index zero) of the KS functional on $\mathrm{Gr}\left(n,M\right)$.

\begin{figure}[t]
    \centering
    \includegraphics[width=\linewidth]{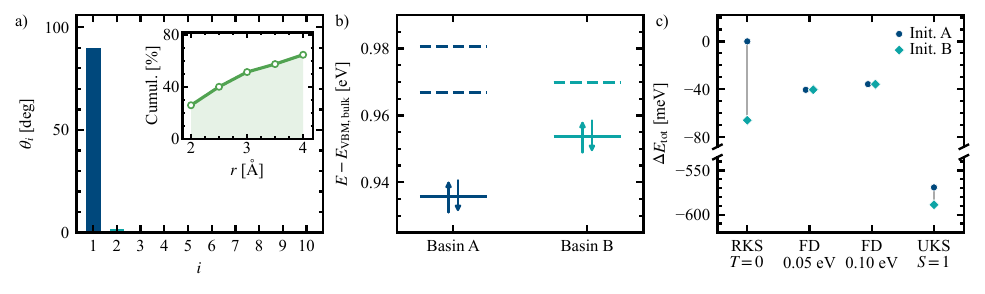}
    \caption{Microscopic orbital signature and mechanistic origin of electronic bistability in SiC-$V_{\rm Si}^0$. (a)~Top ten Grassmann principal angles $\theta_i$ (descending) between the $126$-dimensional occupied subspaces of Basin~A and Basin~B, highlighting the single dominant rotation $\theta_1=89.84^\circ$ (dark blue) relative to the remaining near-zero angles (teal). Inset: cumulative radial fraction of the integrated real-space charge density difference $\left|\Delta\rho\left(\mathbf{r}\right)\right|$ enclosed within distance $r$ from the vacancy center. (b)~In-gap $t_2$ defect KS eigenvalues relative to the bulk valence-band maximum ($E-E_{\rm VBM,bulk}$) for Basin~A (dark blue) and Basin~B (teal); solid horizontal bars with antiparallel spin arrows denote the doubly occupied level and dashed bars denote the two unoccupied levels. (c)~Total-energy differences $\Delta E_{\rm tot}$ (referenced to $T=0$ closed-shell RKS initialized from Basin~A, with a broken vertical axis) obtained from exact DFT restarts initialized at Basin~A (dark blue circles) and Basin~B (teal diamonds) under four electronic protocols: $T=0$ closed-shell RKS, finite-temperature Fermi-Dirac (FD) smearing at $\sigma=0.05\text{ eV}$ and $0.10\text{ eV}$, and spin-polarized triplet UKS ($S=1$); vertical gray lines connect distinct converged energies.}
    \label{fig:minimal-2}
\end{figure}

\begin{figure}[t]
    \centering
    \includegraphics[width=\linewidth]{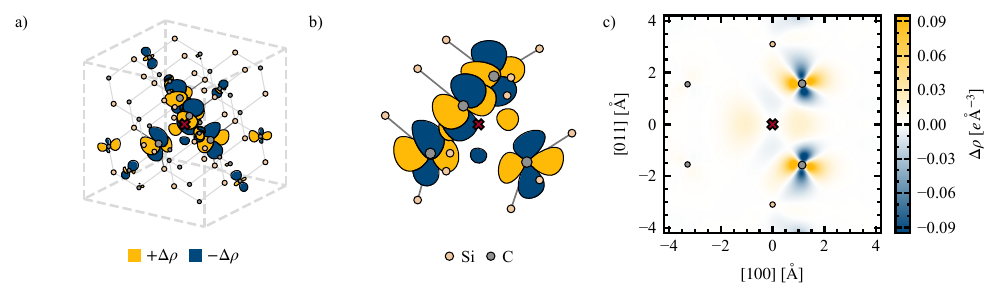}
    \caption{Real-space charge density difference $\Delta\rho\left(\mathbf{r}\right)=\rho_B\left(\mathbf{r}\right)-\rho_A\left(\mathbf{r}\right)$ between Basin~B and Basin~A in SiC-$V_{\rm Si}^0$. (a)~Full 63-atom supercell (dashed gray boundaries) displaying 3D isosurfaces at $\pm 0.015\,e\,\mathrm{\AA}^{-3}$ (yellow: $+\Delta\rho$; dark blue: $-\Delta\rho$) around the silicon vacancy center (red cross). (b)~Magnified local view within $3.55\text{ \AA}$ of the vacancy highlighting the four nearest-neighbor dangling-bond C atoms (enlarged gray spheres; bulk C in gray, Si in beige) and the orthogonal $p$-like lobe reorientation. (c)~Two-dimensional $\Delta\rho\left(\mathbf{r}\right)$ slice in the crystallographic plane spanned by $\left[100\right]$ and $\left[011\right]$ passing through the vacancy center (red cross), showing the quadrupolar redistribution localized on the adjacent C sites.}
    \label{fig:minimal-3}
\end{figure}

To uncover what distinguishes these two minima microscopically, we compare the $126$-dimensional occupied subspaces $\mathbf{C}_A$ and $\mathbf{C}_B$ via the Grassmann principal angles $\theta_i = \arccos\left(\sigma_i\right)$, where $\left\{\sigma_i\right\}_{i=1}^{126}$ are the singular values of $\mathbf{C}_A^\dagger\mathbf{S}\mathbf{C}_B$ (see Fig.~\ref{fig:minimal-2}(a)). It is impressive that a single principal angle reaches $\theta_1=89.84^\circ$, while $125$ of the $126$ occupied orbitals rotate by less than $2^\circ$ (median $0.057^\circ$). The bulk valence manifold stays virtually identical between the two solutions; moving from Basin~A to Basin~B corresponds to an almost exact $90^\circ$ orthogonal swap of a single doubly occupied defect orbital. Real-space inspection of $\Delta\rho\left(\mathbf{r}\right)=\rho_B\left(\mathbf{r}\right)-\rho_A\left(\mathbf{r}\right)$ directly confirms this localized character (see Fig.~\ref{fig:minimal-3} and the inset of Fig.~\ref{fig:minimal-2}(a)): more than half of the integrated density redistribution ($51.5\%$) resides within $3.0\text{ \AA}$ of the vacancy ($64.8\%$ within $4.0\text{ \AA}$), whereas the global density difference is only $0.45\%$ and the net L\"owdin charge on each of the four adjacent C atoms changes by less than $10^{-3}\,e$. Instead of interatomic charge transfer, the alternating lobes in Fig.~\ref{fig:minimal-3}(b) and (c) capture a nearly charge-neutral, quadrupolar reorientation of $p$-like dangling-bond density centered on the same four carbon atoms.

The theoretical origin of this bistability lies in the defect-orbital symmetry of $V_{\rm Si}^0$ in 3C-SiC~\cite{10.1063/1.123299,10.1063/1.124930,PhysRevB.62.6854}. Removing a silicon atom leaves four localized carbon dangling bonds that hybridize in ideal $T_d$ symmetry into a deep $a_1$ state near the valence-band edge and a triply degenerate in-gap $t_2$ manifold, populated as $a_1^2 t_2^2$ in the neutral vacancy~\cite{10.1063/1.123299,PhysRevB.62.6854}. In our supercell, a mild tetragonal ($D_{2d}$) distortion of the surrounding carbon tetrahedron (two $3.147\text{ \AA}$ edges and four $3.188\text{ \AA}$ edges) splits the $t_2$ triplet into a nondegenerate axial $b_2$-like singlet and a quasi-degenerate $e$-like doublet~\cite{PhysRevB.62.6854,PhysRevB.103.195202}, as directly reflected in Fig.~\ref{fig:minimal-2}(b). In Basin~B (the SCF GS), pairing both $t_2$ electrons into the $b_2$-like orbital ($a_1^2 b_2^2$~\cite{PhysRevB.62.6854}) preserves the axial degeneracy of the two unoccupied $e$-like levels (mirrored by the paired lowest Hessian eigenvalues $\lambda_1\approx\lambda_2=3.00\text{ eV}$ in Fig.~\ref{fig:minimal-1}(c)). In Basin~A (spontaneously uncovered by NeurFock), pairing the electrons into one component of the $e$-like doublet triggers spontaneous electronic symmetry breaking through SC Hartree and XC feedback~\cite{PhysRevB.62.6854,10.1021/acs.jctc.4c01404}, splitting the two unoccupied states and lifting the lowest Hessian degeneracy ($\lambda_1=2.05\text{ eV}$, $\lambda_2=2.69\text{ eV}$). Transitioning between these discrete orbital-ordering configurations rotates one doubly occupied orbital onto an orthogonal $t_2$ partner, naturally producing both the $89.84^\circ$ principal angle and the $78.6\text{ mHa}$ connecting barrier~\cite{10.1021/acs.jctc.4c01404}.

Controlled DFT restarts from $\mathbf{D}_A^\star$ and $\mathbf{D}_B^\star$ across alternative occupation and spin protocols provide a sharp mechanistic test of this picture (see Fig.~\ref{fig:minimal-2}(c)). Under zero-temperature closed-shell RKS, strict idempotency $\mathbf{P}^2=\mathbf{P}$ enforces integer occupation and keeps both basins separated by $-65.8\text{ meV}$. Introducing finite-temperature Fermi-Dirac smearing ($\sigma=0.05$ or $0.10\text{ eV}$) distributes fractional weight across all three $t_2$ orbitals and immediately merges both restarts into a single unique state ($\left|\Delta E_{\rm tot}\right|<10^{-5}\text{ meV}$), consistent with the known tendency of electronic smearing to average $t_2$-descended occupations in SiC-$V_{\rm Si}^0$~\cite{PhysRevB.103.195202}. Conversely, lifting spin restriction to the Hund's-rule triplet ($S=1$, $2.0\,\mu_{\rm B}$) substantially lowers the total energy by over $0.56\text{ eV}$ relative to closed-shell RKS~\cite{10.1063/1.123299,10.1063/1.124930,PhysRevB.103.195202}, yet retains two distinct SC basins separated by $-19.5\text{ meV}$. Even in the triplet state, zero-temperature integer occupation still selects two orbitals out of the three-level $b_2\oplus e$ manifold, leaving a single discrete hole in either $b_2$ or $e$; orbital-ordering bistability therefore persists until fractional occupation lifts the discrete occupation constraint.

Taken together, these findings highlight a defining capability of dynamics-driven $\hat{v}_{\rm XC}\left(\mathbf{r}\right)$. Trained solely on thermally perturbed bulk 3C-SiC without ever encountering a silicon vacancy, NeurFock captures the NSC functional response of $v_{\rm XC}\left(\mathbf{r}\right)$ with sufficient fidelity to reconstruct both the conventional SCF GS and a competing symmetry-broken local minimum, along with the intervening energy barrier and local curvature on $\mathrm{Gr}\left(n,M\right)$. Guided by the true local Riemannian dynamics, NeurFock moves beyond single-state prediction to actively explore competing attractors on complex KS energy landscapes.

\subsection{Ablation studies and architectural hyperparameters}

To separate the roles of the $E\left(3\right)$-equivariant GNN, the real-space semi-local density descriptors $z_{\rm dens}\left(\mathbf{r}\right)$ (Eq.~\eqref{eq:s1-readout}), and the inter-state difference term $\mathcal{L}_{\rm diff}$ in the training objective (second term of Eq.~\eqref{eq:s1-loss}), we compare four models trained on the 64-atom 3C-SiC dataset under identical data, initialization, optimization, and self-consistent gradient-flow settings (Tab.~\ref{tab:hyperparams}): the complete model (Full), a purely local baseline that removes the graph network and relies solely on pointwise density descriptors (w/o GNN), a purely graph-based model that removes $z_{\rm dens}\left(\mathbf{r}\right)$ (w/o $z_{\rm dens}$), and a model trained with only the single-state potential loss without $\mathcal{L}_{\rm diff}$ (w/o $\mathcal{L}_{\rm diff}$). All four variants are evaluated zero-shot on both the planar $\Sigma 3$-SiC twin boundary and the SiC-$V_{\rm Si}^0$ point defect (Tab.~\ref{tab:ablation}).

\begin{table}[h]
\centering
\caption{Architectural and training hyperparameters of NeurFock used in the controlled ablation study.}
\label{tab:hyperparams}
\setlength{\tabcolsep}{7pt}
\begin{tabular}{lclc}
\toprule
Parameter & Value & Parameter & Value \\
\midrule
Integral blocks $J$ & 4 & Graph / readout / basis cutoff & $5.0$ / $5.5$ / $6.5$~\AA \\
AO feature channels $d_c$ & 32 & Edge feature dimension $d_s$ & 64 \\
Angular momentum $L_{\max}^{\rm atom}$ / $L_{\max}^{\rm probe}$ & 3 / 4 & Readout MLP width & 256 \\
Model parameters (Full) & $3.61\times 10^{6}$ & Training steps / batch size & $20{,}000$ / 48 \\
Learning rate (cosine) & $5\times 10^{-4}\to 10^{-5}$ & Training time ($4\times$A100) & $10.85$~h \\
\botrule
\end{tabular}
\end{table}

\begin{table}[h]
\centering
\caption{Controlled ablation of NeurFock trained on 64-atom bulk 3C-SiC and evaluated zero-shot on $\Sigma 3$-SiC (64 atoms) and SiC-$V_{\rm Si}^0$ (63 atoms) from the MINAO initial guess. Validation columns report the real-space potential MSE and the relative error of inter-state potential differences on 40 validation bulk structures; OOD metrics follow Tab.~\ref{tab:ood-full6}, with Band MAE evaluated over $\left[-4,4\right]$~eV. The best accuracy value in each column for each system is highlighted in bold.}
\label{tab:ablation}
\setlength{\tabcolsep}{4pt}
\small
\begin{tabular}{llcccccccc}
\toprule
Variant & System & Params & Val. $v_{\rm XC}$ MSE / $\Delta v_{\rm XC}$ err. & DM MAE & $\mathbf{H}$ MAE & $\varepsilon_\rho$ & $\varepsilon_E$ & Force MAE & Band MAE \\
 & & & [$\text{Ha}^2$] / rel. & & [meV] & [\%] & [meV/atom] & [meV/\AA] & [meV] \\
\midrule
Full & $\Sigma 3$-SiC & 3.61M & $\mathbf{3.90\times 10^{-6}}$ / \textbf{0.033} & $\mathbf{1.77\times 10^{-5}}$ & \textbf{0.12} & \textbf{0.079} & \textbf{0.17} & 5.05 & \textbf{0.82} \\
w/o GNN & $\Sigma 3$-SiC & 0.29M & $3.32\times 10^{-5}$ / 0.089 & $2.34\times 10^{-5}$ & 0.15 & 0.138 & 0.25 & 5.07 & 1.76 \\
w/o $z_{\rm dens}$ & $\Sigma 3$-SiC & 3.57M & $7.88\times 10^{-6}$ / 0.106 & $5.26\times 10^{-5}$ & 0.31 & 0.345 & 1.04 & 19.22 & 4.70 \\
w/o $\mathcal{L}_{\rm diff}$ & $\Sigma 3$-SiC & 3.61M & $4.66\times 10^{-6}$ / 0.036 & $1.83\times 10^{-5}$ & \textbf{0.12} & 0.083 & \textbf{0.17} & \textbf{4.85} & 1.05 \\
\midrule
Full & SiC-$V_{\rm Si}^0$ & 3.61M & $\mathbf{3.90\times 10^{-6}}$ / \textbf{0.033} & $\mathbf{3.31\times 10^{-5}}$ & \textbf{0.16} & \textbf{0.110} & \textbf{0.28} & \textbf{5.86} & 2.94 \\
w/o GNN & SiC-$V_{\rm Si}^0$ & 0.29M & $3.32\times 10^{-5}$ / 0.089 & $3.68\times 10^{-5}$ & 0.27 & 0.131 & 0.29 & 7.81 & 5.27 \\
w/o $z_{\rm dens}$ & SiC-$V_{\rm Si}^0$ & 3.57M & $7.88\times 10^{-6}$ / 0.106 & $6.80\times 10^{-4}$ & 1.73 & 0.515 & 2.14 & 95.55 & 10.22 \\
w/o $\mathcal{L}_{\rm diff}$ & SiC-$V_{\rm Si}^0$ & 3.61M & $4.66\times 10^{-6}$ / 0.036 & $3.69\times 10^{-5}$ & 0.17 & 0.117 & 0.34 & 6.26 & \textbf{2.66} \\
\botrule
\end{tabular}
\end{table}

The ablation reveals a clear physical synergy between the equivariant graph network and the real-space density prior. Evaluating semi-local density descriptors $z_{\rm dens}\left(\mathbf{r}\right)$ directly on the quadrature grid introduces negligible architectural overhead (under $1\%$ additional parameters) while anchoring the local potential response and preventing the sharp degradation seen in the w/o $z_{\rm dens}$ variant. Conversely, removing the $E\left(3\right)$-equivariant GNN (w/o GNN) deprives the readout of the spatial neighborhood context required to capture higher-order gradient structure in GGA potentials, substantially worsening validation potential and differential-response errors, roughly doubling OOD band errors, and degrading vacancy forces. Beyond semilocal PBE, NeurFock is designed for general XC functionals along Jacob's Ladder: for nonlocal hybrid functionals such as HSE06, short-range exact exchange depends explicitly on two-center DM blocks and cannot be expressed through pointwise density descriptors alone, making the equivariant atomic-pair graph backbone indispensable for the nonlocal accuracy and cross-scale transferability demonstrated in Sec.~\ref{sec:hse}. Finally, omitting the inter-state difference loss (w/o $\mathcal{L}_{\rm diff}$) weakens differential-response supervision and degrades validation and DM accuracy, confirming the complementary role of all three components in the complete model.

\subsection{What if we directly regress the matrix elements of $\mathbf{V}_{\rm XC}$?}
\label{sec:vxc-matrix}

In the main text, we supervise the real-space scalar potential $v_{\rm XC}\left(\mathbf{r}\right)$ instead of regressing the AO-basis matrix $\mathbf{V}_{\rm XC}\left[\mathbf{D}\right]$ directly. To isolate the effect of this choice, we retain NeurFock's $O\left(3\right)$-equivariant backbone and operator encoder, replacing only the real-space readout $\mathcal{H}\left(\mathbf{r}\right)$ with an equivariant matrix readout that predicts on-site and periodic atom-pair blocks of $\hat{\mathbf{V}}_{\rm XC}\left[\mathbf{D}\right]$ directly. This matrix-readout variant preserves the same fundamental physical constraints as NeurFock, including exact $O\left(3\right)$ equivariance, Hermiticity ($\hat{\mathbf{V}}_{\rm XC}=\hat{\mathbf{V}}_{\rm XC}^\dagger$), cell-size-independent periodic aggregation, and the identical Grassmann-manifold flow with exact analytic $\mathbf{H}_{\rm core}$ and $\mathbf{J}\left[2\mathbf{D}\right]$. Both models are trained on the same three small-cell datasets with identical Grassmann state ensembles, paired inter-state response supervision, and training budgets, and are evaluated zero-shot across all four OOD structures.

\begin{table}[h]
\centering
\caption{Zero-shot OOD comparison between real-space potential learning (Field $v_{\rm XC}\left(\mathbf{r}\right)$) and direct AO-matrix regression (Matrix $\mathbf{V}_{\rm XC}$) under identical training datasets, physical symmetries, and self-consistent Grassmann-manifold flows. On the validation sets of the training geometries, all three direct matrix models reach $1.8$--$2.8$~meV MAE in both $\mathbf{V}_{\rm XC}$ and $\Delta\mathbf{V}_{\rm XC}$. Non-converged entries fail to reach the stationarity threshold and retain large residual gradients. Observables follow Tab.~\ref{tab:ood-full6}, with $\mathbf{H}$ MAE evaluated at the final DM and Band MAE reported over $\left[-2,2\right]/\left[-4,4\right]$~eV. The best accuracy value in each column for each system is highlighted in bold.}
\label{tab:vxc-matrix-ablation}
\setlength{\tabcolsep}{4pt}
\small
\begin{tabular}{llccccccc}
\toprule
System & Target & Conv. & DM MAE & $\mathbf{H}$ MAE & $\varepsilon_\rho$ & $\varepsilon_E$ & Force MAE & Band MAE [meV] \\
 & & & & [meV] & [\%] & [meV/atom] & [meV/\AA] & $\left[-2,2\right]/\left[-4,4\right]$ \\
\midrule
$\left(8,0\right)$ CNT & Field $v_{\rm XC}\left(\mathbf{r}\right)$ & \textbf{Yes} & $\mathbf{1.96\times 10^{-6}}$ & \textbf{0.03} & \textbf{0.021} & \textbf{0.01} & \textbf{0.68} & \textbf{0.21 / 0.45} \\
$\left(8,0\right)$ CNT & Matrix $\mathbf{V}_{\rm XC}$ & No & $1.63\times 10^{-1}$ & 6.14 & 5.827 & $1.77\times 10^{4}$ & $1.76\times 10^{4}$ & 77.90 / 69.33 \\
\midrule
Bilayer MoS$_2$ & Field $v_{\rm XC}\left(\mathbf{r}\right)$ & \textbf{Yes} & $\mathbf{3.38\times 10^{-5}}$ & \textbf{0.20} & \textbf{0.065} & \textbf{0.23} & \textbf{2.82} & \textbf{1.66 / 1.14} \\
Bilayer MoS$_2$ & Matrix $\mathbf{V}_{\rm XC}$ & No & $2.22\times 10^{-1}$ & 230.18 & 48.249 & $3.15\times 10^{5}$ & $1.95\times 10^{4}$ & 334.50 / 940.90 \\
\midrule
$\Sigma 3$-SiC & Field $v_{\rm XC}\left(\mathbf{r}\right)$ & \textbf{Yes} & $\mathbf{5.83\times 10^{-6}}$ & \textbf{0.04} & \textbf{0.031} & \textbf{0.01} & \textbf{1.04} & \textbf{0.66 / 0.60} \\
$\Sigma 3$-SiC & Matrix $\mathbf{V}_{\rm XC}$ & No & $2.64\times 10^{-1}$ & 35.72 & 42.241 & $9.53\times 10^{4}$ & $7.02\times 10^{3}$ & 479.79 / 833.90 \\
\midrule
SiC-$V_{\rm Si}^0$ & Field $v_{\rm XC}\left(\mathbf{r}\right)$ & Yes & $\mathbf{9.73\times 10^{-6}}$ & \textbf{0.15} & \textbf{0.025} & \textbf{0.02} & \textbf{1.71} & \textbf{1.53 / 0.99} \\
SiC-$V_{\rm Si}^0$ & Matrix $\mathbf{V}_{\rm XC}$ & Yes & $9.58\times 10^{-4}$ & 1.66 & 0.379 & 14.79 & 17.30 & 25.44 / 13.98 \\
\botrule
\end{tabular}
\end{table}

The zero-shot comparison reveals a striking divergence between the two representations (Tab.~\ref{tab:vxc-matrix-ablation}). In our tests, direct matrix regression achieves validation accuracy comparable to real-space field learning on the training geometries while strictly obeying every symmetry and Grassmann-manifold constraint; yet once deployed zero-shot inside the iterative self-consistent flow on unseen OOD geometries, it loses generalization almost entirely. Across the extended nanotube, bilayer MoS$_2$, and the $\Sigma 3$ twin boundary, the matrix-driven flow fails to reach stationarity, leaving the final electronic state severely distorted in charge density, total energy, atomic forces, and band structure. Even on the silicon vacancy, where removing an atom preserves the underlying bulk bond topology closely enough for the flow to terminate at a stationary point, every electronic observable remains roughly an order of magnitude less accurate than real-space NeurFock.

This contrast stems from three intertwined physical factors. First, an AO matrix element
\begin{align}
    V_{\mu\nu}^{{\rm XC},ab}=\int_{\Omega}\chi_{a\mu}^*\left(\mathbf{r}\right)v_{\rm XC}\left(\mathbf{r}\right)\chi_{b\nu}\left(\mathbf{r}\right)d\mathbf{r}
\end{align}
entangles the local XC response with the specific spatial orientations, orbital overlaps, and bonding geometry of atom pair $\left(a,b\right)$. When an unseen structure introduces pair environments absent from training, such as interlayer van der Waals pairs in bilayer MoS$_2$, inverted stacking across the $\Sigma 3$ twin plane, or extended periodic neighbors in the larger nanotube, a matrix readout must extrapolate across a high-dimensional tensor space of novel two-center orbital couplings~\cite{nigam2022equivariant}. By contrast, the scalar potential $v_{\rm XC}\left(\mathbf{r}\right)$ directly reflects the nearsightedness of electronic matter~\cite{nearsight}: even across a newly created van der Waals gap or stacking fault, every real-space probe samples familiar local density environments, and exact numerical quadrature automatically projects this scalar field onto arbitrary unseen atom pairs with physically exact overlap decay~\cite{deeph-r}.

Second, iterative self-consistent evolution amplifies matrix-prediction errors far more strongly than single-step prediction~\cite{li2021kohn}. Even when a matrix model predicts individual states accurately, small inconsistencies scattered across unseen off-diagonal matrix blocks no longer correspond to matrix elements of any underlying real-space potential $v_{\rm XC}\left(\mathbf{r}\right)$. Fed back step after step into the gradient flow, these incoherent block errors accumulate and drive the trajectory into oscillations or divergence away from the physical solution~\cite{li2021kohn}. Projecting a single smooth scalar potential $\hat{v}_{\rm XC}\left(\mathbf{r}\right)$ onto the AO basis via $\langle\chi_\mu\vert\hat{v}_{\rm XC}\vert\chi_\nu\rangle$ naturally keeps all on-site and off-site blocks mutually consistent, suppressing unphysical drift and preserving smooth, monotonic convergence~\cite{10.1063/5.0341316}.

Finally, real-space supervision offers far richer spatial information than integrated matrix elements. While matrix integration compresses sub-orbital variations into discrete basis projections, learning the continuous scalar field $v_{\rm XC}\left(\mathbf{r}\right)$ exposes the full three-dimensional landscape of the XC potential across thousands of probe coordinates per state. Shifting supervision from AO matrix elements to the real-space scalar potential therefore decouples electronic-structure physics from the choice of AO basis and local bonding topology~\cite{deeph-r}, allowing exact orbital projection to stabilize zero-shot self-consistent generalization. Importantly, this mechanism also clarifies why the nonlocal hybrid-functional branch $\hat{\mathbf{X}}_{\rm SR}\left[\mathbf{D}\right]$ in Sec.~\ref{sec:hse} remains stable despite operating on sparse atom-pair blocks: in HSE06, the nonlinear local XC potential is still anchored by the real-space field $\hat{v}_{\rm XC}\left(\mathbf{r}\right)$, while the sparse matrix branch supplies only a short-range exact-exchange correction that is intrinsically linear in $\mathbf{D}$ and naturally decays with orbital overlap.